\documentclass[letterpaper]{article}
\usepackage[preprint]{aaai2027}
\usepackage[hyphens]{url}
\usepackage{graphicx}
\usepackage{natbib}
\usepackage{caption}
\usepackage{booktabs}
\usepackage{pdfpages}
\title{What Online Attention Measures and Misses:\\ Evidence from Fresh Produce Markets}
\author{Jiuyi Zheng, Gan Xu, Yizhen Wang, Yi Shang}
\affiliations{University of Missouri}

\begin{document}
\maketitle
\begin{abstract}
Social sensing systems often use discussion volume to monitor real-world disruptions. Yet the events that attract the most attention may differ from those with the largest price movements, and stable discussion volume can conceal changes in public concerns. We investigate these two measurement problems in four U.S. fresh produce markets. We link 225,926 Reddit posts and comments to public health notices, shipment records and over one million wholesale price observations. Our framework combines event comparisons with a decomposition of topic counts into overall discussion volume and topic share. We use language models to classify discussion and negative binomial regression to estimate how topic shares vary with prices. First, market-related discussion and wholesale price changes ranked the two types of disruption in opposite orders. On average, discussion more than doubled during seven food safety events but changed little during twelve supply shortfalls. Seasonally adjusted wholesale prices rose by 2\% and 22\%, respectively. Second, across 1,580 product-weeks, a 10\% wholesale price increase over four weeks was associated with a 36\% larger share of threads discussing rising or unusually high prices (95\% CI 24--48\%), while total product mentions remained nearly unchanged. These findings show why social sensing systems should validate sensitivity by disruption type and measure topic composition alongside discussion volume.
\end{abstract}

\section{Introduction}
The reliability of digital traces matters because web searches and social media posts are increasingly used to monitor real-world conditions. Searches have tracked influenza~\citep{polgreen2008searches}, and tweets have been used to locate floods~\citep{arthur2018floods} and assess hurricane damage~\citep{kryvasheyeu2016damage}. Counting searches or posts to measure a disruption assumes that online attention rises with its magnitude. Yet attention can depend on the type of disruption as well as its magnitude. U.S. evening news covered earthquakes and volcanic eruptions abroad far more often than droughts and food shortages with comparable numbers of deaths~\citep{eisensee2007news}. If online attention also depends on type, a monitoring system that counts posts will miss some large disruptions. When do digital traces provide reliable measurements of real-world conditions?

\begin{figure}[t]
\centering
\includegraphics[width=\columnwidth]{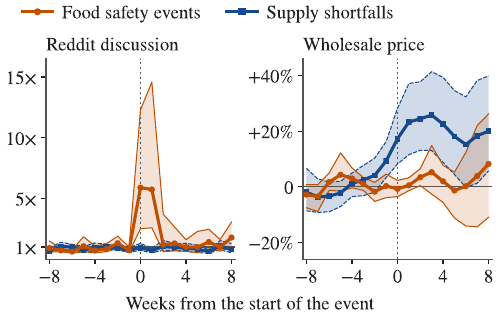}
\caption{Reddit discussion (left) and wholesale prices (right) around the start of an event, averaged over seven food safety events and twelve supply shortfalls. Discussion jumps in food safety events and stays level in supply shortfalls, while prices climb in supply shortfalls and change little in food safety events. Discussion is the number of market-related threads as a multiple of its average in the eight weeks before the event. Prices are the percentage change from those weeks after subtracting the change over the same weeks in other years. Bands are 95\% bootstrap intervals.}
\label{fig:overview}
\end{figure}

Two types of disruption in California's Salinas Valley left opposite patterns in online discussion and wholesale lettuce prices. In November 2019, the Centers for Disease Control and Prevention (CDC) advised consumers to avoid romaine lettuce from the valley during an \textit{E.~coli} outbreak~\citep{cdc2019salinas}. Within three days, the Reddit communities we study had more threads about lettuce safety, supply or prices than in the previous eight weeks combined, and all of the new threads concerned safety. Wholesale prices followed their usual seasonal course over the first two weeks. In the fall of 2025, plant disease reduced lettuce yields in the same valley~\citep{markon2025lettuce}. By early November, wholesale prices had nearly doubled since the summer, but advertised supermarket prices had barely changed. Discussion of lettuce safety, supply or prices in the same communities averaged less than one thread a week. A system monitoring the lettuce market would have detected the warning in Reddit discussion and the smaller harvest in wholesale prices.

A shopper may have good reason to discuss an outbreak even if lettuce prices barely change. Conversely, a harvest loss may raise wholesale prices before shoppers encounter higher prices in stores. These cases raise two questions about social sensing, the use of online activity to detect real-world events~\citep{arthur2018floods}. Which disruptions become visible in online discussion? When the number of product mentions changes little, what do shifts in the topics of discussion reveal about market conditions? We measure overall activity by the number of threads that mention a product and semantic content by the share of these threads that discuss each topic. Fresh produce markets suit both questions because the U.S. Department of Agriculture (USDA) records wholesale prices and shipments whether or not people discuss them.

We ask the first question about 19 events in the U.S. markets for avocados, lettuce, onions and cucumbers. Seven are food safety events that the CDC announced to the public. Twelve are supply shortfalls found in shipment records, in which national shipments of a product were at least 10\% below their usual level. Market-related discussion is measured by the weekly number of relevant Reddit threads, which concern a product's safety, supply, quality, price changes or purchase. We compare this discussion and seasonally adjusted wholesale prices with their levels before each event and ask whether the type of event with the larger price increase also shows the larger increase in discussion.

Our event comparisons show which disruptions draw attention. On average, discussion increased more during food safety events, while wholesale prices rose more during supply shortfalls (Figure~\ref{fig:overview}). Spikes in discussion marked six of the seven food safety events and only three of the twelve supply shortfalls. In these markets, online discussion gave a more reliable measure of food safety events than of supply shortfalls. Public visibility may explain the difference, as news coverage rose during food safety events and stayed near its pre-event level during supply shortfalls.

Topic shares reveal price concerns that aggregate counts miss. Across all weeks from 2019 to 2026, the share of threads discussing rising or unusually high prices grew as wholesale prices rose, while the number of threads mentioning a product changed little. During food safety events, the number of threads mentioning the product also stayed at its pre-event level while the number about food safety nearly tripled.

The main contributions of this paper are fourfold.
\begin{itemize}
\item \textbf{A multi-source framework for evaluating social sensing reliability.} We develop an analytical framework that integrates social media discussion, wholesale and retail prices, shipment records, public health notices, news coverage and search activity. By linking digital traces with independently measured market conditions, the framework enables systematic evaluation of what online attention captures and what it misses.
\item \textbf{An event-based characterization of selective online attention.} We combine independently identified disruptions, event-based comparisons, seasonal adjustment and statistical inference to investigate how online attention varies across disruption types. We reveal that market-related discussion and wholesale price responses rank food safety events and supply shortfalls in opposite orders, highlighting the importance of disruption type and public visibility in interpreting digital traces.
\item \textbf{A semantic decomposition of online discussion.} We combine language model-assisted semantic classification with longitudinal count regression to distinguish changes in aggregate discussion volume from changes in topic composition. We demonstrate that a 10\% wholesale price increase over four weeks is associated with a 36\% larger share of threads discussing rising or unusually high prices, while aggregate product mentions remain nearly unchanged.
\item \textbf{An empirical assessment of the reliability and limitations of social sensing.} Through human annotation audits, classification error correction, sensitivity analyses and comparisons across information sources, we examine the robustness and limitations of online measurements. Our findings provide practical guidance for designing social sensing systems that account for event visibility, measurement uncertainty and semantic composition.
\end{itemize}

\section{Related Work}

\subsection{Digital Traces as Measurements}

Measurements built from digital traces are subject to two kinds of error~\citep{sen2021total}. The people who leave the traces may not represent the population of interest, and the traces may not reflect the condition they are used to measure. The second kind can be examined by comparing online activity with an independent record of the same condition, which shows where the two agree and where they diverge~\citep{tufekci2014big}. One comparison asks whether online activity improves forecasts. Search data reduced nowcast errors for U.S. sales of motor vehicles and parts~\citep{choi2012predicting}, and gains varied from negligible to large across films, video games, songs and influenza~\citep{goel2010predicting}. Another comparison asks whether areas with more online activity also experienced greater damage from the same event. Twitter activity per resident in New Jersey zip code areas correlated moderately with Hurricane Sandy damage per resident, and the correlation was weakest on the day of landfall~\citep{kryvasheyeu2016damage}. In both comparisons, the correspondence depended on what was measured and when.

Online activity can also move away from the condition it is used to track. Google Flu Trends underestimated U.S. influenza activity with its original model during the 2009 pandemic and overestimated it in most weeks between 2011 and 2013~\citep{cook2011assessing,lazer2014parable}. In two studies that recorded both news coverage and case counts, online activity followed the coverage more closely than the case counts. In the 2013 Dutch measles outbreak, weekly tweets correlated more strongly with news articles than with reported cases~\citep{mollema2015disease}. Comments in the r/Coronavirus subreddit followed news exposure more closely than COVID-19 incidence~\citep{gozzi2020collective}.

\subsection{Attention to Different Types of Events}

Attention also differs by type of event, in amount, timing and content. Television news covered some types of natural disaster far more often than others~\citep{eisensee2007news}. Twitter users posted more before hurricanes and during or after tornadoes and floods~\citep{niles2019social}. Initial CDC reports of foodborne illness drew more immediate online attention than recall announcements~\citep{jung2021initial}. Across 26 crises, the information people shared on Twitter differed between human-induced crises and natural hazards~\citep{olteanu2015expect}. Comparing attention and market outcomes across types requires measuring both for more than one type of event. Market outcomes of produce disruptions have been studied for a single event~\citep{arnade2009consumer,spalding2023economic} and for several events of the same type~\citep{palma2010potential}. The closest design we found measured both attention and a market outcome for two types of foodborne outbreak at one restaurant chain~\citep{kalaitzandonakes2025chipotle}. We measure online discussion and wholesale prices for two types of disruption across four produce markets.

\subsection{Content of Online Discussion}

The content of posts can carry information that the number of posts does not. During the 2012--2013 influenza season, tweets that reported an infection followed weekly outpatient visits for influenza-like illness more closely than tweets with influenza keywords, which also jumped when influenza was in the news~\citep{broniatowski2013national}. In food markets, a nowcast built from prices quoted in Indonesian tweets tracked official daily food prices~\citep{kim2017nowcasting}. Tweet counts tended to rise when prices moved sharply in either direction, so a surge alone said little about which way prices had moved~\citep{kim2017nowcasting}. A monthly score of price direction in Reddit posts correlated positively with the U.S. all-items consumer price index, whereas the share of posts using price words correlated negatively~\citep{saito2026inflation}.

The closest comparison for our analysis of content is a study of online attention to flour from 2017 to 2020~\citep{jung2022flour}. Mentions of flour-related illness made up about 90,000 of 22 million online mentions of flour and rose with recall announcements, while total mentions followed holiday baking and stay-at-home orders. A rise in total mentions therefore signals attention to a product without showing whether its safety, price or availability drew that attention. The events in that study were recall announcements. Our food safety events also come from public notices. We add supply shortfalls, which shipment records identify even when no public notice does. We also link topic shares to weekly wholesale prices to examine whether the content of discussion changes with market conditions.

\section{Data and Measurement}

Our framework links Reddit discussion from January 2019 to September 2026 with outbreak notices, shipment records and wholesale prices for avocados, lettuce, onions and cucumbers in the United States. The notices and the shipment records identify the type and timing of each event. We used the Reddit data to measure how much people discussed each product and which topics they discussed. Weekly wholesale prices provide an independent record of price changes. News articles, Google searches and supermarket advertisements are used to examine possible explanations for the results.

\begin{table}[t]
\centering
\small
\setlength{\tabcolsep}{4pt}
\begin{tabular}{@{}llrr@{}}
\toprule
Event & Start & Before & After \\
\midrule
\multicolumn{4}{@{}l}{\textit{Food safety events}} \\
Salinas romaine, \textit{E.~coli} & Nov 21, 2019 & 7 & 29 \\
Red onions, \textit{Salmonella} & Jul 31, 2020 & 0 & 55 \\
Greenhouse salads, \textit{Salmonella} & Jul 14, 2021 & 2 & 2 \\
Diced onions, \textit{Salmonella} & Oct 23, 2023 & 2 & 4 \\
Restaurant onions, \textit{E.~coli} & Oct 22, 2024 & 2 & 21 \\
Sonora cucumbers, \textit{Salmonella} & Nov 27, 2024 & 2 & 9 \\
Florida cucumbers, \textit{Salmonella} & May 19, 2025 & 4 & 4 \\
\addlinespace
\multicolumn{4}{@{}l}{\textit{Supply shortfalls}} \\
Cucumbers, 11\% below usual & Jan 25, 2021 & 0 & 0 \\
Avocados, 11\% below usual & Aug 16, 2021 & 6 & 8 \\
Cucumbers, 10\% below usual & Mar 7, 2022 & 1 & 2 \\
Onions, 10\% below usual & May 23, 2022 & 6 & 4 \\
Cucumbers, 15\% below usual & Aug 29, 2022 & 0 & 0 \\
Lettuce, 13\% below usual & Apr 10, 2023 & 3 & 2 \\
Lettuce, 17\% below usual & Jan 1, 2024 & 4 & 2 \\
Avocados, 11\% below usual & Sep 23, 2024 & 23 & 8 \\
Lettuce, 22\% below usual & Dec 2, 2024 & 7 & 4 \\
Lettuce, 12\% below usual & Aug 11, 2025 & 11 & 4 \\
Cucumbers, 12\% below usual & Dec 15, 2025 & 0 & 1 \\
Lettuce, 15\% below usual & Feb 2, 2026 & 1 & 3 \\
\bottomrule
\end{tabular}
\caption{Events in the main comparison. Before and After are thread-weeks, in which a relevant thread counts once in each week it is active. They cover the eight weeks before the start and the five weeks from the start. The percentages give the difference between shipments in the first four weeks of a shortfall and their usual level.}
\label{tab:events}
\end{table}

\subsection{Food Safety Events and Supply Shortfalls}

We study two types of event. A food safety event is an outbreak linked to one of the four products, such as the 2019 \textit{E.~coli} outbreak linked to Salinas romaine. These events are taken from the outbreak notices of the CDC~\citep{cdc2026notices}. A supply shortfall is a period in which less of a product is shipped than usual, such as the lettuce shortfall of August to November 2025, when plant disease reduced the harvest in the same valley. We find these periods in USDA records of the pounds of each product shipped from domestic growing districts or imported since January 2021~\citep{usda2026movement}. The usual level of shipments is their average in the same weeks of the two years before and the two years after. A shortfall starts when shipments are at least 10\% below that level in one week and also over the four weeks that begin with it.

We compare the seven food safety events and twelve supply shortfalls that did not overlap with a different type of event or disruption to the same product (Table~\ref{tab:events}, Appendix A). The shortfalls cover all four products, and the food safety events cover lettuce, onions and cucumbers. The supplementary tables after the appendix list the 37 documented disruptions to these products, which are 14 food safety events and 23 production losses, trade restrictions and changes in demand. A food safety event starts when the product is named or recalled. Weeks begin on Monday, and week 0 is the week that contains the start date. Weeks 0 to 4 of each event are compared with the eight weeks before week 0.

The two types are identified in different ways. CDC notices select publicly announced events. The shipment rule selects a physical deficit, whether or not anyone announced it. Comparing them shows which disruptions a system that monitors online discussion would detect.

Some production losses also became public through reports in the trade press. We found nine of them, in which weather, plant disease or a disaster cut or delayed a harvest. The five that did not overlap with a different type of event or disruption to the same product are compared with the food safety events in the same way. Three of these, all in lettuce, also appear among the shortfalls in Table~\ref{tab:events}.

\subsection{Reddit Discussion}

Our Reddit data come from 39 communities about cooking, grocery shopping, restaurant work, farming, news and individual U.S. cities, which are listed in the supplementary tables. We collected 225,926 texts that mention at least one of the four products, including comments on posts with a product in the title~\citep{heitmann2026arctic}. A text is relevant if it discusses a product's safety, supply, quality, price changes or purchase in the U.S. market, while recipes and gardening advice are left out. The collection was first narrowed with keyword rules and a classifier, and the remaining texts were then labeled by Claude Opus 5.5 and Claude Sonnet 5.5 under a written codebook (Appendix B). This left 4,665 relevant texts in 1,102 threads. Two human annotators labeled 40 texts with the same codebook and reached a Cohen's $\kappa$ of 0.75 for relevance, 0.93 for food safety and 0.89 for rising prices. On 200 texts, the model labels and one of the annotators reached 0.61, 0.86 and 0.63.

\subsection{Overall Activity and Topic Shares}

A post and its comments are treated as one thread, and threads are counted in three ways for each product and week. Overall activity, or total mentions, is the number of threads that mention the product. Market-related discussion, or discussion for short, is the number of relevant threads, which contain at least one relevant text about the product. Topic counts are the numbers of threads about food safety and about rising prices. A thread is about food safety when one of its texts concerns an outbreak, contamination, illness or recall linked to the product, such as a comment that asks whether onions bought before a recall are safe to eat. It is about rising prices when one of its texts says that the price rose or is unusually high, such as a post that says avocados have doubled in price. A thread counts once in each week in which it meets the criterion, and sums over weeks are given in thread-weeks.

A topic count can grow because more threads mention the product or because a larger share of them raises the topic. Let $N$ be the number of threads that mention a product in a week, $Y$ the number of these that discuss a topic, and $q$ their share. For positive counts,
\[
Y = Nq, \qquad \Delta\log Y = \Delta\log N + \Delta\log q .
\]
This decomposition separates a change in overall activity from a change in semantic content. Table~\ref{tab:example} gives an example of each. The topic count grows by the same amount in both cases, once through overall activity and once through the share. We report changes in content as relative changes in the share, so the second case is an increase of 30\%.

\begin{table}[t]
\centering
\small
\setlength{\tabcolsep}{6pt}
\begin{tabular}{@{}lrrr@{}}
\toprule
 & Overall & Topic & Topic \\
 & activity ($N$) & share ($q$) & count ($Y$) \\
\midrule
First period & 1,000 & 1.0\% & 10 \\
\addlinespace
\multicolumn{4}{@{}l}{\textit{Second period}} \\
More threads & 1,300 & 1.0\% & 13 \\
Larger share & 1,000 & 1.3\% & 13 \\
\bottomrule
\end{tabular}
\caption{Two ways for a topic count to grow by 30\%, with constructed numbers.}
\label{tab:example}
\end{table}

\subsection{Wholesale Prices}

The USDA publishes daily wholesale prices for produce markets in ten cities~\citep{usda2026terminal}. From about 1.06 million of these quotes we compute a weekly price index for each product with the time-product dummy method~\citep{eurostat2022multilateral}. The method regresses log prices on item and week effects, so the index follows the price of the same variety, package, size and origin over time. Because fresh produce prices move with the seasons, we measure how far the index moved after an event beyond its usual movement at that time of year. The usual movement is the average movement over the same weeks in the two years before and the two years after. It is subtracted on the log scale, and the average over the five weeks is reported in percent. We use this seasonally adjusted change in wholesale prices to measure the market price response to each event. For food safety events, we also examine how discussion varies with the number of reported illnesses. These measures describe different consequences of a disruption.

\subsection{Comparing Event Types}

For each of the five weeks from the start of an event, we take the log ratio of the relevant thread count to its weekly average in the eight weeks before the event. A constant of 0.5 is added to both because some weeks have no threads. The change in discussion is the average of the five log ratios, and we report it as a multiple of the pre-event level. Overall activity and the topic counts are treated in the same way.

We ask whether the event type with the larger average wholesale price increase also shows the larger increase in market-related discussion. We estimate each difference as the average for supply shortfalls minus the average for food safety events. Changes in discussion are averaged across events in log units. The five weeks of an event are also compared with the same weeks of the two years before and the two years after. Confidence intervals come from a bootstrap over events, and $p$-values come from an exact permutation test of the event types.

\subsection{Weekly Model}

The weekly model relates semantic content to wholesale prices in every week. For product $p$ in week $t$, let $Y_{pt}$ be the number of relevant threads or of threads about one topic, $N_{pt}$ the number of threads that mention the product, and $R_{pt}$ the change in the log price index over the previous four weeks. The superscripts $+$ and $-$ mark its positive and negative values. We fit a negative binomial model with
\[
\begin{array}{@{}l@{}}
\log \mathrm{E}[Y_{pt}] = \log N_{pt} + \beta_1 R_{pt}^{+} + \beta_2 R_{pt}^{-} \\[2pt]
\qquad {} + \alpha_p + \mu_{m(t)} + \tau_{y(t)},
\end{array}
\]
where $\alpha_p$, $\mu_{m(t)}$ and $\tau_{y(t)}$ are product, calendar month and year effects. Because $\log N_{pt}$ enters with a coefficient of one, $\beta_1$ describes the change in the share $q$ that goes with a price increase. It is reported as the ratio of the share after a 10\% increase over four weeks to the share with no price change. Weeks without a thread on the topic enter as counts of zero. The model for overall activity has $N_{pt}$ as its outcome and no term for $\log N_{pt}$. In a second version, shipments and food safety events replace the price change (Appendix D).

The four-week price change is available for all 1,580 product-weeks from March 2019 to September 2026. For 1,150 of them, at least two of the four surrounding years have prices for the same weeks without a documented disruption. In these weeks with comparison years, a price change can be split into seasonal and abnormal parts (Appendix D). Confidence intervals come from a bootstrap over blocks of eight weeks, and compared models use the same resamples.

\section{Which Disruptions Draw Online Attention}

\subsection{Discussion and Wholesale Prices}

Market-related discussion increased more during food safety events, while wholesale prices rose more during supply shortfalls (Figure~\ref{fig:overview}). In the eight weeks before the start, both types averaged less than one relevant thread a week. In the five weeks from the start, food safety events averaged 3.5 threads a week, while supply shortfalls stayed below one (Table~\ref{tab:events}).

Overall activity stayed close to its pre-event level in both types of event. The difference appeared when we restricted the count to market-related discussion. This measure reached 2.20 times its pre-event level during food safety events and 0.90 times that level during supply shortfalls. Wholesale prices showed the opposite order. After seasonal adjustment, they rose by 22\% on average in the twelve supply shortfalls and by 2\% in the seven food safety events (Table~\ref{tab:contrasts}). The differences between the two types have opposite signs, at $-0.89$ log units in discussion and 21 percentage points in prices.

\begin{table}[t]
\centering
\small
\setlength{\tabcolsep}{2pt}
\begin{tabular}{@{}lrrrr@{}}
\toprule
 & Short- & Food & & \\
 & falls & safety & Difference & $p$ \\
\midrule
\multicolumn{5}{@{}l}{\textit{Change from the eight weeks before}} \\
Overall activity & 0.99 & 1.00 & $-0.02$ [$-0.30$, $0.24$] & .93 \\
Relevant threads & 0.90 & 2.20 & $-0.89$ [$-1.61$, $-0.29$] & .002 \\
\quad Food safety & 0.96 & 2.71 & $-1.03$ [$-1.71$, $-0.47$] & $<$.001 \\
\quad Rising prices & 0.81 & 0.97 & $-0.18$ [$-0.46$, $0.05$] & .35 \\
Wholesale price & $+22\%$ & $+2\%$ & $21$ [$9$, $35$] & .031 \\
\addlinespace
\multicolumn{5}{@{}l}{\textit{Difference from the same weeks of other years}} \\
Relevant threads & 1.05 & 2.42 & $-0.84$ [$-1.55$, $-0.19$] & .007 \\
Wholesale price & $+14\%$ & $-7\%$ & $21$ [$6$, $35$] & .044 \\
Shipments & $-12\%$ & $+7\%$ & $-19$ [$-27$, $-10$] &  \\
\bottomrule
\end{tabular}
\caption{Averages by event type in the five weeks from the start of an event. Differences are supply shortfalls minus food safety events, computed before rounding. The upper part gives the change from the eight weeks before the event, and the change in prices is seasonally adjusted. The lower part compares the five weeks with the same weeks of the two years before and the two years after. Threads are shown as ratios, averaged over events in log units, and their difference is also in log units. Prices and shipments are in percent, and their difference is in percentage points. Brackets give 95\% confidence intervals. Shipment data cover five of the seven food safety events.}
\label{tab:contrasts}
\end{table}

\begin{figure*}[t]
\centering
\includegraphics[width=\textwidth]{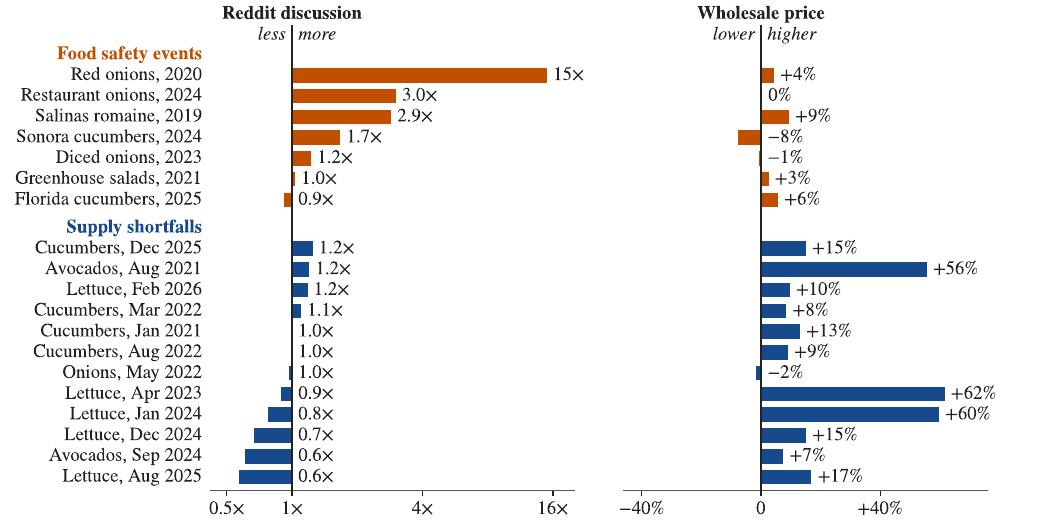}
\caption{Change in Reddit discussion and wholesale prices in each of the 19 events. Each row is one event, and each bar is the average over the five weeks from the start. The vertical lines mark no change. Discussion is a multiple of its average in the eight weeks before the event and is drawn on a log scale. Prices are the percentage change from those eight weeks after subtracting the change over the same weeks in other years. Events are sorted within each type by discussion.}
\label{fig:events}
\end{figure*}

The two Salinas cases illustrate this difference (Figure~\ref{fig:events}). Over the first five weeks, discussion was 2.9 times its pre-event level after the outbreak of 2019 and 0.6 times that level in the lettuce shortfall that began in August 2025. After seasonal adjustment, wholesale prices over the same weeks rose by 9\% in the first case and by 17\% in the second.

Discussion rose in five of the seven food safety events and stayed near its pre-event level in the other two (Figure~\ref{fig:events}). The largest increase followed the red onion outbreak of 2020, which drew 44\% of the thread-weeks in these events. The other six events averaged 1.60 times their pre-event level. Most weeks of the supply shortfalls had no relevant thread.

After seasonal adjustment, wholesale prices rose in eleven of the twelve supply shortfalls, with the largest increases in lettuce and avocados. In all seven food safety events they changed by less than 10\%.

The two measures also gave opposite orders within lettuce and within cucumbers (Table~\ref{tab:settings}). In onions, prices changed little in either type of event. Averaged within the three products that had both types of event, the differences are smaller than across all 19 events, at $-0.66$ log units in discussion ($p=.05$) and 15 percentage points in prices ($p=.08$). Part of the gaps therefore comes from the mix of products.

For these three products, the same opposite orders appear from 2021 on, the period covered by both the outbreak notices and the shipment records. In these years, discussion averaged 1.42 times its pre-event level in food safety events and 0.91 times that level in supply shortfalls. Wholesale prices rose by 21\% in the shortfalls and did not change on average in the food safety events. The gap in discussion is $-0.44$ log units (95\% CI $-0.86$ to $-0.09$), about half of the $-0.89$ over all 19 events, as the two events with the most threads came in 2019 and 2020. The orders are also opposite when each event is compared with the same weeks of other years (Table~\ref{tab:contrasts}). Table~\ref{tab:settings} reports other event windows, sets of events and definitions of a shortfall.

\subsection{Label Accuracy}

Among the texts that pass our keyword rules, the model labels capture an estimated 68\% of the relevant ones in food safety events and 48\% in supply shortfalls, based on one annotator's reading of 272 texts. Corrected for labeling errors, discussion averaged 1.67 times its pre-event level in food safety events and 0.89 times that level in supply shortfalls, a difference of $-0.64$ log units (95\% CI $-1.31$ to $-0.07$). With separate error rates for each type of event, the difference is $-1.02$ (95\% CI $-1.82$ to $-0.19$) when texts with low classifier scores count as not relevant and $-0.82$ (95\% CI $-2.38$ to 0.80, Table~\ref{tab:corrected}) when their error rate is estimated as well. The annotator read 32 such texts, and none was relevant.

\subsection{Topics and Timing}

\begin{figure}[!t]
\centering
\includegraphics[width=\columnwidth]{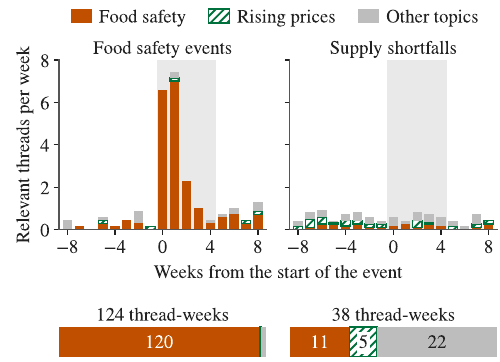}
\caption{Relevant threads by topic around the start of an event. The upper panels show the average number per event in each week, with weeks 0 to 4 shaded. The lower bars give the thread-weeks in these five weeks over the seven food safety events and the twelve supply shortfalls. Threads about both food safety and rising prices are shown as food safety. Other topics include quality, supply, purchase and price decreases.}
\label{fig:weeks}
\end{figure}

Food safety accounted for nearly all the additional discussion during food safety events (Figure~\ref{fig:weeks}). Of the 124 market-related thread-weeks during these events, 120 concerned food safety. The 38 during supply shortfalls were spread over food safety, rising prices and other topics such as quality and supply. Threads about rising prices did not become more frequent in either type of event (Table~\ref{tab:contrasts}).

\begin{table}[t]
\centering
\small
\setlength{\tabcolsep}{5pt}
\begin{tabular}{@{}lrr@{}}
\toprule
 & Discussion & Wholesale price \\
\midrule
\multicolumn{3}{@{}l}{\textit{Compared with the eight weeks before week 0}} \\
Weeks 0 to 4 & $-0.89$ [$-1.61$, $-0.29$] & 21 [9, 35] \\
Weeks 1 to 4 & $-0.66$ [$-1.41$, $-0.07$] & 21 [8, 36] \\
\addlinespace
\multicolumn{3}{@{}l}{\textit{Compared with the eight weeks before week 1}} \\
Weeks 1 to 5 & $-0.01$ [$-0.51$, 0.35] & 18 [6, 32] \\
\bottomrule
\end{tabular}
\caption{Differences between event types when the weeks of the comparison change, supply shortfalls minus food safety events. Week 0 contains the start of the event. Discussion is in log units and prices are in percentage points. Brackets give 95\% confidence intervals.}
\label{tab:timing}
\end{table}

Attention to food safety events was concentrated around the announcement. Of the 124 thread-weeks, 98 fell in weeks 0 and 1, and by week 4 discussion was back at its pre-event level. The gap in discussion between the types of event therefore depends on where week 0 enters the comparison (Table~\ref{tab:timing}). Leaving out week 0 reduces the gap by about a quarter. Moving the start one week later places week 0 among the weeks before the event, and the gap is close to zero.

Wholesale prices moved more gradually. After seasonal adjustment, prices in supply shortfalls were climbing before the start and peaked in week 3 at 26\% above their pre-event level (Figure~\ref{fig:overview}). The gap in prices is therefore about 20 percentage points in every row of Table~\ref{tab:timing}.

\subsection{Size of the Disruption and Reported Losses}

Discussion rose most in the food safety events with the most illnesses. The rank correlation between illnesses and the change in discussion is 0.86 across the seven food safety events of the main comparison ($p=.02$) and 0.58 across all 14 in our data ($p=.03$, Appendix C). Without the two largest outbreaks, it is 0.34 ($p=.29$).

Shortfalls with a larger drop in shipments did not draw more discussion. A threshold of 15\% gives four shortfalls, one each in onions and avocados and two in lettuce, and discussion averaged 0.76 times its pre-event level. Wholesale prices were 21\% higher on average than in the same weeks of other years. They had risen by only 6\% from the eight weeks before, as prices in three of the four had already averaged more than 20\% above other years (Appendix C).

Production losses that were reported in the trade press drew little discussion as well. In the five that we compare, discussion averaged 0.86 times its pre-event level, and wholesale prices rose by 12\% on average after seasonal adjustment. Compared with the food safety events, the difference is $-0.94$ log units in discussion (95\% CI $-1.75$ to $-0.21$) and 10 percentage points in prices (95\% CI 2 to 17).

\subsection{Weekly Shipments, Prices and Discussion}

In weekly data since 2021, wholesale prices were higher when shipments were lower, while discussion jumped when a food safety event began (Table~\ref{tab:shipments}). The second version of the weekly model relates each measure to shipments and to the first five weeks of each food safety event (Appendix D). When shipments were 10\% below their usual level, wholesale prices were 15\% higher, and the share of relevant threads was 14\% higher (95\% CI $-1\%$ to 27\%). The share about rising prices was 34\% higher, and 8\% higher without avocados. In the weeks of a food safety event, the share of relevant threads was nearly six times as high, while prices were about the same as in other weeks with similar shipments.

\begin{table}[t]
\centering
\small
\setlength{\tabcolsep}{4pt}
\begin{tabular}{@{}lrr@{}}
\toprule
 & Shipments & Weeks of a food \\
 & 10\% lower & safety event \\
\midrule
Wholesale price & 1.15 [1.11, 1.19] & 1.05 [0.96, 1.14] \\
Advertised price & 1.03 [1.02, 1.04] & 1.01 [0.98, 1.04] \\
\addlinespace
\multicolumn{3}{@{}l}{\textit{Reddit threads}} \\
Overall activity & 1.01 [0.96, 1.06] & 1.25 [0.97, 1.50] \\
Relevant & 1.14 [0.99, 1.27] & 5.85 [2.85, 8.55] \\
About food safety & 1.02 [0.80, 1.42] & 16.34 [7.32, 32.08] \\
About rising prices & 1.34 [1.10, 1.53] & 1.85 [0.58, 3.77] \\
\addlinespace
News articles & 1.02 [0.99, 1.06] & 1.67 [1.29, 2.19] \\
Google searches & 1.00 [0.97, 1.03] & 1.32 [1.09, 1.66] \\
\bottomrule
\end{tabular}
\caption{Weekly prices, discussion, news and searches when shipments were lower and in the weeks of a food safety event. Values are ratios with 95\% confidence intervals. The first column is for four-week shipments 10\% below their usual level, and the second is for the first five weeks of each food safety event since 2021. Overall activity is the number of threads that mention the product, and the next three rows are shares of these threads. The ratios for threads compare average counts, whereas Table~\ref{tab:contrasts} averages the changes within events on the log scale.}
\label{tab:shipments}
\end{table}

\subsection{Large Price Increases and Spikes in Discussion}

On average, discussion after large increases in wholesale prices was close to that in ordinary weeks. We identified 36 price increases of at least 15\% over four weeks that started outside the supply shortfalls and the documented disruptions, with a median of 25\% and a maximum of 95\% at their peaks. We matched 33 of them to ordinary weeks of the same product with a similar number of relevant threads in the preceding eight weeks. Ordinary weeks fall outside the disruptions, the shortfalls and these increases.

\begin{table}[t]
\centering
\footnotesize
\setlength{\tabcolsep}{2.2pt}
\begin{tabular}{@{}lrrrrr@{}}
\toprule
 & $n$ & Before & After & Matched & Ratio \\
\midrule
Food safety events & 7 & 0.34 & 3.54 & 0.26 & 2.69 [1.52, 5.03] \\
Supply shortfalls & 12 & 0.65 & 0.63 & 0.41 & 1.15 [1.01, 1.31] \\
\addlinespace
Price increases & 33 & 0.35 & 0.49 & 0.43 & 1.05 [0.91, 1.22] \\
\quad Peak below 30\% & 23 & 0.22 & 0.31 & 0.33 & 1.01 [0.88, 1.17] \\
\quad Peak at least 30\% & 10 & 0.65 & 0.90 & 0.65 & 1.17 [0.86, 1.54] \\
\bottomrule
\end{tabular}
\caption{Discussion after price increases and events. Before and After are relevant threads a week, averaged over the eight weeks before the start and the five weeks from it. These are raw averages, whereas Table~\ref{tab:contrasts} averages the changes within events on the log scale. Matched is the average over the same five weeks for the matched weeks. Ratio divides the change in discussion by the change in the matched weeks, with a 95\% confidence interval. Peak is the largest four-week price change within an increase.}
\label{tab:increases}
\end{table}

Relative to the matched weeks, discussion was 1.05 times as high after these increases. In supply shortfalls it was 1.15 times as high, as discussion fell further in their matched weeks (Table~\ref{tab:increases}). After the increases that peaked at 30\% or more, discussion averaged 0.9 relevant threads a week, compared with 3.5 during food safety events.

Spikes in discussion marked nearly every food safety event and few of the price increases. As a retrospective illustration of monitoring, we defined a spike as a weekly count of relevant threads above the 95th percentile for that product in ordinary weeks over the full study period (Appendix C). Six of the seven food safety events had a spike in the first five weeks, compared with three of the twelve supply shortfalls, four of the 36 price increases and 7\% of ordinary five-week periods. Adding Reddit counts, topic shares and other online signals to past prices also yielded no consistent improvement in price forecasts one or four weeks ahead (Appendix D). The number of relevant threads thus revealed little about large price increases, while the topics of discussion shifted as wholesale prices rose.

\section{What Semantic Content Reveals}

\subsection{Wholesale Prices and Topic Shares}

\begin{figure}[t]
\centering
\includegraphics[width=\columnwidth]{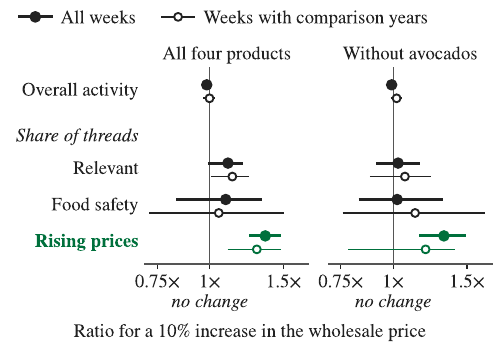}
\caption{Overall activity and topic shares when wholesale prices rose. Threads about rising prices took a larger share, while overall activity changed little. Each point is the ratio for a 10\% increase in the wholesale price over four weeks compared with no change, with its 95\% confidence interval. Overall activity is the number of threads that mention the product, and the other three rows are shares of these threads. Table~\ref{tab:topicshares} gives the number of product-weeks.}
\label{fig:topics}
\end{figure}

Weeks with higher four-week wholesale price growth had a larger share of threads discussing rising prices, while the number of threads mentioning the product changed little (Figure~\ref{fig:topics}). Threads discussing rising or unusually high prices accounted for 279 of 98,564 thread-weeks (0.28\%). Across 1,580 product-weeks, the estimated share was 1.36 times as large for a 10\% wholesale price increase over four weeks as for no change (95\% CI 1.24 to 1.48). The corresponding ratio for overall activity was 0.98 (0.96 to 1.01). In the 1,150 product-weeks with comparison years, the ratio for rising prices was 1.29 (1.10 to 1.48). A topic this rare can grow by a third and leave overall activity nearly unchanged.

The shares of relevant threads and of threads about food safety changed less (Figure~\ref{fig:topics}). Over all weeks, the ratio for rising prices is 1.23 times that for relevant threads (95\% CI 1.12 to 1.39, Table~\ref{tab:topicshares}) and 1.03 times without lettuce (0.90 to 1.35, Appendix D).

The share about rising prices grew with wholesale prices in both avocados and lettuce, which account for 227 of the 279 thread-weeks about rising prices. Without avocados, the ratio is 1.32 (95\% CI 1.15 to 1.49). With separate month and year effects for each product, the ratio for all four is 1.27 (Appendix D). For single products, it is 1.22 for avocados, 1.28 for lettuce, 1.06 for onions and 0.99 for cucumbers.

\subsection{What Threads About Rising Prices Say}

Threads that report a price increase also took a larger share as wholesale prices rose. The label for rising prices covers prices that rose and prices that are unusually high. One annotator reviewed 40 sampled texts with this label and 22 potential misses identified by a second model (Appendix B). We estimate that 59\% of labeled texts reported an increase or commented on a post reporting one (95\% CI 49 to 70\%), while the others called the product expensive, expected a higher price or said neither. When we used the audit to estimate which texts met this narrower definition, the ratio for a 10\% increase in wholesale prices was 1.37 (95\% CI 1.18 to 1.58, Table~\ref{tab:checked}).

\subsection{Price Level and Price Change}

Threads about rising prices were more common after prices had risen and also when prices had already been high. To separate the two, the price four weeks earlier was added to the weekly model (Table~\ref{tab:directions}). The ratio for an increase is 1.38 among weeks that started from the same price and 1.11 among weeks that ended at the same price. Among weeks with the same four-week change, a starting price 10\% higher went with a share 1.24 times as high (95\% CI 1.15 to 1.31), or 1.12 times without avocados (0.94 to 1.21, Table~\ref{tab:pricelevel}).

\begin{table}[t]
\centering
\small
\setlength{\tabcolsep}{6pt}
\begin{tabular}{@{}lrr@{}}
\toprule
Weeks compared & 10\% increase & 10\% decrease \\
\midrule
All weeks & 1.36 [1.24, 1.48] & 1.26 [1.04, 1.42] \\
\quad Without lettuce & 1.25 [1.04, 1.57] & 0.91 [0.61, 1.33] \\
Same starting price & 1.38 [1.23, 1.52] & 0.98 [0.79, 1.15] \\
Same ending price & 1.11 [0.98, 1.24] & 1.23 [1.02, 1.40] \\
\bottomrule
\end{tabular}
\caption{Threads about rising prices after a 10\% increase or decrease in the wholesale price over four weeks. Values are ratios of their share to the share with no price change, with 95\% confidence intervals. The last two rows compare weeks that started from, or ended at, the same price.}
\label{tab:directions}
\end{table}

The share was also larger after wholesale prices fell, and this result came from lettuce alone. For a 10\% decrease, the ratio is 1.26 over the four products and 0.91 without lettuce. Four weeks before decreases of at least 10\%, lettuce prices stood on average 27\% above their level over the study period. Among weeks that started from the same price, the ratio for a decrease is 0.98. Price concerns may reflect both recent increases and prices that remain high.

\subsection{Topics During Food Safety Events}

Semantic content also shifted during food safety events while overall activity changed little. The number of threads about food safety averaged 2.71 times its pre-event level, compared with 1.00 times for overall activity (Table~\ref{tab:contrasts}). In the weekly data since 2021, the share of threads about food safety was about 16 times as high in the weeks of these events as in other weeks, while overall activity was 1.25 times as high (95\% CI 0.97 to 1.50, Table~\ref{tab:shipments}).

\section{Possible Explanations for Selective Attention}

\subsection{News Coverage and Google Searches}

News coverage is one possible explanation for the gap in discussion between the two types of event. During food safety events, 68 of 124 market-related thread-weeks came from threads that began with a news report or official notice. None of the 38 during supply shortfalls came from such threads. Public reports therefore supplied a visible starting point for much of the safety discussion.

News coverage also followed the same order as Reddit discussion. English-language articles from U.S. outlets that mention each product were counted in the GDELT database~\citep{gdelt2017doc}, and their change was measured in the same way. Coverage averaged 1.37 times its pre-event level in food safety events and stayed close to its pre-event level in supply shortfalls. Events with more coverage also drew more discussion. In a linear regression across the 19 events that includes the change in coverage, the gap in discussion between the event types narrows from $-0.89$ to $-0.56$ log units (95\% CI $-1.92$ to $0.26$). When news coverage is added to the weekly model in Table~\ref{tab:shipments}, the ratio for relevant threads in the weeks of a food safety event falls from 5.85 to 3.34 (Appendix D).

Google searches followed the same order. Searches for the name of the product~\citep{google2026trends} were nearly a third higher in the weeks of a food safety event than in other weeks (Table~\ref{tab:shipments}). Across the 19 events, searches averaged 1.15 times their pre-event level during food safety events and stayed at their pre-event level during supply shortfalls. The difference was $-0.15$ log units (95\% CI $-0.36$ to $0.05$).

Trade restrictions can disrupt supply like a shortfall but are announced to the public like an outbreak, and news coverage also rose after them. Over the five in our data that did not begin during or soon after another event, coverage averaged 1.19 times its pre-event level, between supply shortfalls and food safety events (Appendix C). After the tariffs of March 2025, which lasted three days, coverage rose for all four products and discussion hardly rose for any of them. The halt of Mexican avocado imports in February 2022 brought the largest rises of the five in both coverage and discussion, and half of the thread-weeks that followed came from threads that began with news. These patterns are compatible with public visibility playing a role in online attention.

\subsection{Retail Prices}

A second possible explanation lies in the prices that consumers see. Little of the wholesale price increase in supply shortfalls appeared in supermarket advertisements or in the consumer price index during the same five weeks. Advertised prices are the promotional prices of participating stores~\citep{usda2026retail}. After the same seasonal adjustment, advertised prices changed by less than 1\% on average in the twelve supply shortfalls (95\% CI $-2\%$ to 1\%), while wholesale prices rose by 22\%. The consumer price index for lettuce, which follows prices in stores, rose by 3\% on average in the five lettuce shortfalls, compared with 33\% for wholesale prices in the same events~\citep{bls2026lettuce}.

Yet threads about rising prices followed wholesale prices in the weekly data. In a model of the 1,564 product-weeks that have both price series, the share of these threads was 1.36 times as high for a 10\% increase in wholesale prices over four weeks (95\% CI 1.24 to 1.50) and 1.00 times as high for the same increase in advertised prices (95\% CI 0.78 to 1.19). Without avocados, the corresponding estimates were 1.32 and 1.25, and their difference was uncertain (Table~\ref{tab:retailmodel}).

\section{Discussion}

Most food safety events became visible in online discussion once they were announced, while most supply shortfalls drew little discussion. The two types of disruption can reach consumers by different routes. A warning spreads through the CDC's notice and the news about it, while a supply shortfall may reach consumers mainly through store prices. News coverage in our sample also rose more during food safety events, and online activity followed news coverage more closely than case counts in earlier studies of measles and COVID-19~\citep{mollema2015disease,gozzi2020collective}. These patterns are consistent with the framework of \citet{kasperson1988social}, in which the circulation of information can amplify responses to risk. A social sensing system tested only on announced events would therefore appear more sensitive than it is.

Discussion and wholesale prices also reflect different consequences of a disruption. Discussion rose most in the two outbreaks with the most reported illnesses, while wholesale prices were higher when shipments were lower. An outbreak can attract considerable attention for its health consequences even when its wholesale price response is small. A study that uses discussion volume as a measure therefore has to state which of these outcomes it is meant to capture.

Little of the wholesale price increase in the shortfalls appeared in store prices, which may help explain why they drew little discussion. A similar gap appeared in 2017, when heavy rains in California raised the farm price of head lettuce by nearly half and affected retail prices only briefly~\citep{stewart2018monitoring}.

The topics of discussion shifted toward food safety during food safety events and toward rising prices as wholesale prices rose, while overall activity changed little. In the study of flour, mentions of illness likewise rose with recalls~\citep{jung2022flour}. Linking topic shares to weekly wholesale prices shows that the content of discussion also moves with market conditions. For researchers tracking markets through social media, reporting the share of threads on each topic alongside the total count can help distinguish a shift in what people discuss from a general rise in attention to the product.

Threads about rising prices did not become more frequent on average during the twelve shortfalls. Yet across all weeks, their share increased with wholesale prices. The event comparison starts when shipments cross a threshold and averages counts over five weeks. The weekly analysis relates a topic's share to the preceding four weeks of price movement, including weeks outside those events. These threads are also rare, at fewer than one per product in an average five-week period. A relationship across weeks can therefore coexist with little discussion at the onset of an individual shortfall.

The type of a disruption and the way it became public are closely tied in our data. The CDC announced every food safety event, while supply shortfalls were selected whether or not anyone announced them. The gap in discussion may therefore reflect the news as well as the events themselves. Wholesale prices may also reach discussion through the news, or through store prices that the advertisements do not cover. Online mentions of egg prices jumped after news coverage intensified in the week that wholesale egg prices peaked~\citep{kagaya2025attention}.

Taken together, the results suggest that digital traces measure a disruption more reliably when it is visible to the public. A study that uses online activity to measure a condition can therefore begin by asking how users would learn about it. Labeling errors can also differ by type of event and should be estimated separately for each. In fresh produce markets, a spike in discussion can point a monitor to a possible food safety event, and price records are needed to find individual price increases.

\section{Limitations and Ethical Considerations}

The comparison covers food safety events announced by the CDC and supply shortfalls large enough to appear in national shipments. A shortfall can also reflect weaker demand, and in four of the twelve, prices were below those in the same weeks of other years. Wholesale prices do not capture costs such as illness or losses to the firms involved.

We collected posts from 39 Reddit communities. Reddit is used by 40\% of U.S. adults aged 18 to 29 but by only 6\% of those aged 65 or older~\citep{pew2026social}. The texts were labeled by language models, and the labeling errors were estimated from texts read by one annotator, 272 for relevance and 62 for rising prices.

The texts were posted publicly, but their authors were not asked for consent. We replaced account names with numbers before analysis and report aggregate results without quoting individual texts. The lists of events and communities are in the supplementary tables. The code, the weekly measures and the labels will be deposited in a public repository when the paper is published. In these files, each text is represented by its Reddit ID instead of its wording, because the archive can hold texts that were later deleted from Reddit.

Only 29 of the 75 product-weeks with a spike fell between the start of a food safety event and two weeks after its end. Public reports based on these spikes should be checked against official notices to avoid unwarranted warnings that could harm growers and sellers.

\section{Conclusion}

In four U.S. produce markets, market-related discussion rose sharply around public safety announcements and changed little around most shipment shortfalls. Total mentions alone obscured shifts in discussion toward food safety and price concerns. Researchers using online discussion to monitor offline conditions should specify which outcome they hope to measure, check performance separately for events with different routes to public attention, and report topic shares alongside total activity.

\section{Acknowledgments}

Claude (Anthropic) and ChatGPT (OpenAI) were used to draft and edit the text, to write code, to make figures and tables, to search for literature and event reports, and to draft and check the classification of the events. The use of language models in labeling the texts is described in the appendix. The authors take full responsibility for the content of the paper.

\bibliography{references}

\section{Appendix A: Data and Events}

\subsection{Documented Disruptions}

The food safety events come from the CDC's table of outbreak notices~\citep{cdc2026notices}. We include every notice in this table whose confirmed or suspected source is one of the four products, including packaged salads with lettuce. Notices for the same product that overlap in time are counted as one event, so the 16 notices give 14 events. The other 23 documented disruptions come from news reports and from trade press such as FreshPlaza, HortiDaily and Blue Book Services. They are nine production losses, nine trade restrictions and five changes in demand. Three members of the research team reviewed a classification of their causes drafted with a language model. They agreed on 19 of the 23 and settled the other four by majority vote. The supplementary tables give the dates of all 37, and the sources will be released with the code.

A food safety event starts on the day the product was first recalled or named as the likely source. It ends on the day the CDC declared the outbreak over, or after ten weeks if the outbreak lasted longer. A production loss starts when supplies were reported to run short. It ends when the reports expected supplies to recover, and the end of the affected season is used when they give no date. Trade restrictions run until they were lifted or withdrawn.

An event overlaps with another event or disruption to the same product when the other one falls between eight weeks before the event starts and two weeks after it ends. Seven food safety events overlap in this way with an event or disruption of a different type, and the main comparison uses the other seven. In lettuce, the outbreak of June 2020 followed the COVID-19 closures, those of November 2020, December 2021 and August 2022 overlapped with production losses, and that of July 2026 began less than a month after a supply shortfall ended. The onion outbreak of 2021 came during the shortage after the summer heat wave, and the Florida cucumber outbreak of 2024 coincided with a wave of viral salad videos.

\subsection{Supply Shortfalls}

The daily shipment records of the USDA give the pounds of each product shipped from domestic growing districts and imported by truck, air and boat~\citep{usda2026movement}. We add them into weekly totals from January 2021 on, over the states, California regions and countries that report in every year. Lettuce is counted from domestic districts, and the other three products are counted from domestic districts and imports.

The usual level of a week is the geometric mean of the shipments in the same week of the two years before and the two years after, and at least two of these years must have data. The usual level of a four-week total is the geometric mean of the totals over the same four weeks of these years. A shortfall starts in the first week that is at least 10\% below its usual level and begins a four-week period whose total is also at least 10\% below its usual level. It ends with the last four-week period that meets both conditions. Shortfalls with fewer than eight weeks between them are counted as one.

This rule finds 18 shortfalls that cover all four products, and the main comparison uses the twelve that do not overlap with a documented food safety event, trade restriction or change in demand. Three avocado shortfalls and one in lettuce overlap with trade restrictions, one in lettuce with the outbreak of August 2022, and one in onions with the outbreak of 2021. Four of the twelve overlap with production losses, which count as the same type of event. They are the onion shortfall of May 2022 and the lettuce shortfalls of April 2023, December 2024 and August 2025.

\subsection{Text Selection}

The texts come from the Arctic Shift archive of Reddit~\citep{heitmann2026arctic}. We collected the posts that name one of the four products in the title or text. In r/news, posts were selected by title. Under posts with a product in the title and at least three comments, we also collected the comments that name a product. This gives 84,360 posts and 141,566 comments.

Two keyword rules narrowed the collection. The first requires a mention of the product itself and sets aside similar names such as green onions, onion rings and avocado oil. The second requires a term about prices, supply, weather, food safety, demand or promotions, or a mention of a region, grower or supplier. Claude Opus 5.6 read samples of the texts that these rules set aside around documented disruptions. Of 300 texts drawn from the 3,275 around production losses, 2 were relevant, and of 150 around food safety events, 3 were. It also read 50 texts that an annotator had labeled and found 24 of the 25 relevant ones.

A classifier then selected the texts most likely to be relevant. It is a logistic regression on sentence embeddings from the Sentence-BERT model all-mpnet-base-v2~\citep{reimers2019sentence}. Its training data are 2,000 texts sampled across types of community, products and periods. Claude, Gemini and ChatGPT labeled each of these texts, and the majority label was used. In five-fold cross-validation, the area under the ROC curve is 0.93. At the cutoff with the highest F1 score, recall is 0.77 and precision is 0.70. The texts at or above this cutoff and the 2,000 training texts were labeled under the codebook. The keyword rules leave 83,203 of the 225,926 collected texts, the classifier leaves 12,417 of these, and 4,665 were labeled relevant.

\subsection{Wholesale Price Index}

The weekly price index follows the prices of individual items. An item is one combination of market, commodity, variety, package, size, origin and organic label, such as a carton of 24 film-wrapped heads of iceberg lettuce from California sold in Chicago. For each product we fit
\[
\log P_{iw} = a_i + b_w + e_{iw},
\]
where $P_{iw}$ is the geometric average price of item $i$ in week $w$, $a_i$ is the usual price level of the item, and $b_w$ is the log price index in that week. This is the time-product dummy method of price statistics~\citep{eurostat2022multilateral}. The reports give no quantities, so all items have equal weight. Each quote is taken at the midpoint of its price range, or of the range that covers most sales where the report gives one. The regressions use about 1.06 million quotes for 4,215 items with at least ten quotes each.

In the seasonal adjustment of an event, each of the two years before and the two years after counts in the weeks for which it has data, and every week needs at least two such years. For an event in 2019 these are 2020 and 2021, and for an event in 2026 they are 2024 and 2025. Price changes are averaged over events in percent. The adjustment raises the average from 11\% to 22\% in supply shortfalls and from $-3\%$ to 2\% in food safety events. The lower part of Table~\ref{tab:contrasts} compares the index, the relevant threads and the shipments themselves with the same weeks in these years, which are averaged on the log scale.

\section{Appendix B: Labels}

\subsection{Codebook and Agreement}

The counts of relevant threads, food safety threads and rising price threads come from labels on individual texts. A text is relevant when it is about buying, selling, price changes, supply, quality or safety of the product in the U.S. market. Recipes, gardening advice, a price with no comparison to an earlier or usual price, and one store that is out of the product with no supply cause are not relevant. A relevant text raises food safety when it concerns an outbreak, contamination, illness or recall linked to the product as sold, and it is about rising prices when it says that the price rose or is unusually high. The codebook also covers supply, quality, demand and who is speaking. A thread begins with news when its opening post is relevant and passes on a news report or an official notice.

The texts were labeled by Claude Opus 5.5 and Claude Sonnet 5.5 with the codebook as their instructions. Two human annotators also labeled the same 40 texts, and one of them labeled 160 more. Table~\ref{tab:agreement} shows how well the annotators agree with each other and how well the model agrees with an annotator.

\begin{table}[!t]
\centering
\footnotesize
\setlength{\tabcolsep}{4pt}
\begin{tabular}{@{}lrrrr@{}}
\toprule
 & \multicolumn{2}{c}{Cohen's $\kappa$} & \multicolumn{2}{c}{Model labels} \\
\cmidrule(lr){2-3}\cmidrule(l){4-5}
Label & Annotators & Model & Precision & Recall \\
\midrule
Relevant & 0.75 & 0.61 & 0.75 & 0.63 \\
Food safety & 0.93 & 0.86 & 0.84 & 0.64 \\
Rising prices & 0.89 & 0.63 & 0.53 & 0.57 \\
\bottomrule
\end{tabular}
\caption{Agreement on the labels used in this paper. Annotators compares the two annotators on 40 texts, and Model compares the model with one annotator on 200 texts. Precision and recall are weighted by the sampling weights of the texts.}
\label{tab:agreement}
\end{table}

\subsection{Correction for Errors in Relevance}

One annotator read the 200 texts of Table~\ref{tab:agreement} and 72 texts from the first five weeks of events, 32 from food safety events and 40 from reported production losses. All texts that pass the keyword rules are divided into four groups. The first is the texts labeled relevant, and the second is other texts in threads with a relevant text. The third is the remaining texts that the models labeled or the classifier scored at 0.30 or higher, and the fourth is the texts with lower scores. The annotator called 85 of the 125 texts read in the first group relevant, 9 of the 44 in the second, 1 of the 71 in the third and none of the 32 in the fourth.

These counts give the share of truly relevant texts in each group, and the 200 texts enter with their sampling weights and their effective sample size. A thread is relevant in a week with the probability that at least one of its texts is relevant. In each of 100,000 repetitions, the shares are drawn from beta distributions with a Jeffreys prior, the relevant threads of every week are drawn with these probabilities, and the events are resampled. The change in each event is computed as in the main comparison.

Table~\ref{tab:corrected} compares the labels as given with two corrections. The first uses one set of shares for all weeks. The second uses separate shares for the event weeks, from the 32 texts for food safety events and from the 40 texts around production losses for supply shortfalls, and the shares of the 200 texts for the weeks before the events.

\begin{table}[!t]
\centering
\footnotesize
\setlength{\tabcolsep}{3pt}
\begin{tabular}{@{}lrrr@{}}
\toprule
 & Labels & \multicolumn{2}{c}{Corrected, shares by} \\
\cmidrule(l){3-4}
 & as given & All weeks & Type of event \\
\midrule
\multicolumn{4}{@{}l}{\textit{Relevant texts captured by the labels}} \\
Food safety & & 68\% [55, 80] & 56\% [24, 86] \\
Shortfalls & & 48\% [29, 65] & 32\% [10, 64] \\
\addlinespace
\multicolumn{4}{@{}l}{\textit{Discussion, multiple of the level before}} \\
Food safety & 2.20 & 1.67 & 3.07 \\
Shortfalls & 0.90 & 0.89 & 1.29 \\
Difference & $-0.89$ & $-0.64$ & $-0.82$ \\
 & {[}$-1.61$, $-0.29${]} & {[}$-1.31$, $-0.07${]} & {[}$-2.38$, 0.80{]} \\
\bottomrule
\end{tabular}
\caption{Discussion in the two types of event before and after correction for labeling errors. The difference is supply shortfalls minus food safety events in log units. The corrected values are medians of the draws, and brackets give 95\% intervals.}
\label{tab:corrected}
\end{table}

\subsection{Audit of the Labels for Rising Prices}

GPT-6.3 Astra read all 541 texts with the label for rising prices and 1,391 other texts, and stated whether each text reports a price increase, calls the product expensive, expects an increase or does none of these. The other texts were relevant texts with a price word, the 200 texts of Table~\ref{tab:agreement}, and samples of the texts labeled not relevant or set aside by the classifier and the keyword rules. One annotator then read 62 texts with the labels, the market data and the answers of GPT-6.3 Astra hidden. Of these, 40 were drawn from the 541 texts in four groups, defined by these answers and by whether the wholesale price had risen by at least 5\% over four weeks. The other 22 were all texts without the label that GPT-6.3 Astra found to report an increase in the U.S. market themselves. The 21 texts with different answers on whether the price rose were read again with both answers shown, and this second reading is final.

On the first reading, the annotator and GPT-6.3 Astra agreed on 32 of the 40 texts. Weighted to all 541 texts, this is an agreement of 79\% (95\% CI 66 to 91\%) and a $\kappa$ of 0.56. After the second reading, an estimated 59\% of the 541 texts report an increase or comment on a post that reports one, 14\% call the product expensive, 11\% expect an increase and 16\% do none of these. The first share is 60\% in weeks with rising wholesale prices and 58\% in other weeks. The annotator confirmed 13 of the 22 potential misses, which stand for about 50 texts in the full collection. Among 263 texts that the classifier or the keyword rules had set aside, GPT-6.3 Astra found none that reports an increase.

Table~\ref{tab:checked} repeats the estimates of this paper with the audit. The 40 texts keep the annotator's answer, and each of the other 501 counts as reporting an increase with the probability estimated for its group. The confirmed misses enter with their sampling weights, and a thread counts once a week. The estimates are averages over 400 draws of these answers, and the answers and the misses are drawn again in each of the 1,000 resamples behind the intervals.

\begin{table}[!t]
\centering
\footnotesize
\setlength{\tabcolsep}{4pt}
\begin{tabular}{@{}lrr@{}}
\toprule
 & Original & Audit-based \\
 & labels & estimate \\
\midrule
\multicolumn{3}{@{}l}{\textit{Wholesale price 10\% higher, all weeks}} \\
All four products & 1.36 [1.24, 1.48] & 1.37 [1.18, 1.58] \\
\quad Over relevant threads & 1.23 [1.12, 1.39] & 1.24 [1.06, 1.47] \\
Without avocados & 1.32 [1.15, 1.49] & 1.34 [1.12, 1.57] \\
Avocados & 1.22 [1.00, 1.63] & 1.33 [1.03, 1.94] \\
Lettuce & 1.28 [1.10, 1.60] & 1.42 [1.18, 1.95] \\
\addlinespace
\multicolumn{3}{@{}l}{\textit{Wholesale price 10\% higher, weeks with comparison years}} \\
All four products & 1.29 [1.10, 1.48] & 1.32 [1.07, 1.66] \\
\addlinespace
\multicolumn{3}{@{}l}{\textit{Other comparisons}} \\
Wholesale price 10\% lower & 1.26 [1.04, 1.42] & 1.31 [0.98, 1.62] \\
Supply shortfalls & 0.81 [0.63, 0.98] & 0.89 [0.69, 1.11] \\
Food safety events & 0.97 [0.88, 1.06] & 0.99 [0.91, 1.10] \\
\bottomrule
\end{tabular}
\caption{Threads about rising prices with the original labels and with the audit-based estimate of which texts report a price increase. Values are ratios with 95\% confidence intervals. The last two rows compare the number of these threads in the first five weeks of the events with the eight weeks before (Table~\ref{tab:contrasts}), and the other rows compare their share of the threads that mention the product.}
\label{tab:checked}
\end{table}

\section{Appendix C: Event Comparisons}

\subsection{Intervals and Tests}

Each confidence interval in the event comparison comes from 10,000 resamples of the events within each type, and the bands in Figure~\ref{fig:overview} come from the same resamples. Events are linked when they began within four weeks of each other. They are also linked when they concern the same product and overlap in time, counting eight weeks before the start and four weeks after the end. Two events that are each linked to a third event of either type are linked as well. Linked events of one type are resampled as one unit. The lettuce shortfalls of August 2025 and February 2026 are linked by this overlap, which gives eleven units of supply shortfalls and seven of food safety events. The $p$-values compare the observed difference with the differences under all 31,824 assignments of the two types to these 18 units. The test assumes that the units are exchangeable between the types.

\subsection{Other Settings}

Table~\ref{tab:settings} repeats the main comparison with other sets of events, event windows, adjustments and definitions of a shortfall. When one event at a time is left out, the difference in discussion lies between $-1.04$ and $-0.57$ log units and the difference in the price change between 17 and 23 percentage points. When one product at a time is left out, the two differences lie between $-1.21$ and $-0.49$ log units and between 15 and 25 percentage points. When one group of communities at a time is left out, the difference in discussion lies between $-0.89$ and $-0.73$ log units. The confidence intervals of all these differences exclude zero. Constants between 0.1 and 1 in place of 0.5 give differences in discussion between $-1.21$ and $-0.71$ log units. Threads with a food safety term such as recall or outbreak, counted over all collected texts without the labels, give a difference of $-1.00$ log units (95\% CI $-1.54$ to $-0.47$).

For the last definition of a shortfall in the table, the average growth of shipments from one year to the next is taken out before the rule is applied. The within-product estimates are averaged with weights of $n_1 n_2/(n_1+n_2)$ for a product with $n_1$ shortfalls and $n_2$ food safety events. Their $p$-values come from an exact test that exchanges the types only among events of the same product and keeps linked events together. In onions, prices changed by $-2\%$ in the shortfall and by 1\% on average in the three food safety events.

\begin{table*}[!t]
\centering
\footnotesize
\setlength{\tabcolsep}{5pt}
\begin{tabular}{@{}lrrrrrrr@{}}
\toprule
 & & \multicolumn{2}{c}{Discussion} & \multicolumn{2}{c}{Price change} & \multicolumn{2}{c@{}}{Price against other years} \\
\cmidrule(lr){3-4}\cmidrule(lr){5-6}\cmidrule(l){7-8}
Setting & Events & Difference & $p$ & Difference & $p$ & Difference & $p$ \\
\midrule
Main comparison & 12/7 & $-0.89$ [$-1.61$, $-0.29$] & .002 & 21 [9, 35] & .031 & 21 [6, 35] & .044 \\
\addlinespace
\multicolumn{8}{@{}l}{\textit{Set of events}} \\
From 2021 on, products with both types & 10/5 & $-0.44$ [$-0.86$, $-0.09$] & .017 & 21 [9, 36] & .058 & 13 [$-3$, 26] & .33 \\
Red onion outbreak of 2020 left out & 12/6 & $-0.57$ [$-0.97$, $-0.18$] & .005 & 21 [9, 35] & .031 & 19 [4, 33] & .081 \\
All food safety events & 12/14 & $-0.82$ [$-1.35$, $-0.38$] & .001 & 23 [9, 39] & .008 & 16 [1, 29] & .060 \\
All supply shortfalls & 18/7 & $-1.00$ [$-1.75$, $-0.37$] & .002 & 18 [8, 34] & .040 & 29 [17, 45] & .002 \\
Reported production losses & 5/7 & $-0.94$ [$-1.75$, $-0.21$] & .058 & 10 [2, 17] & .050 & 19 [$-3$, 38] & .10 \\
\addlinespace
\multicolumn{8}{@{}l}{\textit{Event window and seasonal adjustment}} \\
Three weeks & 12/7 & $-1.35$ [$-2.22$, $-0.62$] & $<$.001 & 21 [10, 33] & .018 & 22 [4, 38] & .068 \\
Nine weeks & 12/7 & $-0.69$ [$-1.31$, $-0.19$] & .005 & 18 [4, 35] & .074 & 18 [7, 28] & .021 \\
Discussion adjusted like prices & 12/7 & $-0.71$ [$-1.55$, 0.03] & .035 &  &  &  &  \\
Prices not adjusted & 12/7 &  &  & 14 [3, 27] & .076 &  &  \\
\addlinespace
\multicolumn{8}{@{}l}{\textit{Definition of a shortfall}} \\
At least 15\% below usual & 4/7 & $-1.06$ [$-1.80$, $-0.48$] & .083 & 4 [$-16$, 17] & .63 & 28 [12, 39] & .008 \\
At least 20\% below usual & 4/7 & $-1.27$ [$-2.08$, $-0.65$] & .067 & 4 [$-16$, 17] & .64 & 29 [12, 40] & .008 \\
Yearly growth taken out & 8/7 & $-0.95$ [$-1.70$, $-0.36$] & .002 & 17 [1, 36] & .15 & 18 [2, 33] & .067 \\
\addlinespace
\multicolumn{8}{@{}l}{\textit{Within products}} \\
Average of the three products & 10/7 & $-0.66$ & .05 & 15 & .08 & 20 & .09 \\
\quad Lettuce & 5/2 & $-0.78$ &  & 27 &  & 30 &  \\
\quad Cucumbers & 4/2 & $-0.14$ &  & 12 &  & 3 &  \\
\quad Onions & 1/3 & $-1.38$ &  & $-3$ &  & 31 &  \\
\bottomrule
\end{tabular}
\caption{Differences under other settings, supply shortfalls minus food safety events, with 95\% confidence intervals and $p$-values. Events gives the number of supply shortfalls and of food safety events. Discussion is in log units and prices are in percentage points. Price change is measured from the eight weeks before the event, and the last two columns compare the price with the same weeks in the other years. The rows on all events add those that overlap with a different type of event or disruption. The row from 2021 on covers cucumbers, lettuce and onions. The other definitions of a shortfall are compared with the seven food safety events of the main comparison.}
\label{tab:settings}
\end{table*}

\subsection{Size of a Disruption}

Illnesses are the final counts published by the CDC and the U.S. Food and Drug Administration (FDA), added up where an event has two notices. They range from 18 to 12,883 across the 14 food safety events. The largest counts are 12,883 in the iceberg lettuce outbreak of July 2026, which is outside the main comparison, and 1,127 in the red onion outbreak of 2020. Discussion reached 13.5 and 15.0 times its pre-event level in these two events and at most 3.0 times that level in the other twelve.

We compared the results at thresholds of 10\%, 15\% and 20\% and used 10\% for the main comparison. At a threshold of 15\% in place of 10\%, for the first week and for the four weeks, the comparison has four shortfalls. The onion shortfall of May 2022 and the lettuce shortfall of August 2025 then start later, on July 25 and September 8, and the lettuce shortfall of December 2024 starts in the same week. An avocado shortfall that starts on December 30, 2024 lasts into the tariffs of March 2025 at the threshold of 10\% and ends before them at 15\%. A threshold of 20\% gives the same four, starting up to two weeks later. In onions, avocados and the lettuce shortfall of 2025, prices had averaged between 21\% and 42\% above other years over the eight weeks before the start. In the lettuce shortfall of December 2024, prices were below other years before and after the start.

Three of the five reported production losses are lettuce losses that overlap in time with shortfalls of the main comparison, in 2023, 2024 and 2025. GPT-6.3 Astra also applied the codebook to all 1,380 texts that passed the keyword rules around the five losses and found about twice as many relevant threads as the original labels. With its labels, discussion averaged 0.83 times its pre-event level, compared with 0.86 with the original labels.

\subsection{Trade Restrictions}

Five of the nine trade restrictions did not begin during another event or within eight weeks after one. They are the threat to close the border in March 2019, the halt of avocado imports in February 2022, the pauses of avocado inspections in June 2024 and August 2026, and the tariff of March 2025 on onions. Over these five, news coverage averaged 1.19 times its pre-event level (95\% CI 1.07 to 1.33) and discussion 1.47 times that level (1.12 to 1.94), while wholesale prices rose by 8\% on average ($-6\%$ to 26\%). Recalls of avocados and guacamole were also in the news during two of them, and without the threads about food safety, discussion averages 1.34 times its pre-event level (0.96 to 1.86).

\subsection{News Coverage and Google Searches}

News coverage is the number of English-language articles from U.S. outlets in GDELT that contain the name of the product, and the search for lettuce includes romaine. The change in coverage is measured in the same way as the change in discussion, without the constant of 0.5. The difference between supply shortfalls and food safety events is $-0.35$ log units (95\% CI $-0.54$ to $-0.15$). Across the 19 events, the correlation of the change in coverage with the change in discussion is 0.58. The change in discussion is then regressed on the change in coverage and an indicator for supply shortfalls by ordinary least squares. The coefficient is $-0.56$ ($-1.92$ to 0.26) for supply shortfalls and 0.94 ($-0.85$ to 1.90) for coverage. The intervals are computed from 10,000 resamples of all 19 events, and linked events are drawn together.

Google searches are weekly U.S. search interest in the name of the product, and their change is measured like that of news coverage. Views of the Wikipedia articles on the products~\citep{wikimedia2026pageviews} changed little in either type of event, at 0.97 times their pre-event level in food safety events and 0.96 times in supply shortfalls.

\subsection{Price Increases and Spikes}

An increase starts in the first week in which the price index is at least 15\% above its level four weeks earlier, and weeks above this threshold that are at most three weeks apart belong to the same increase. We leave out increases that start within a margin around a documented disruption or a supply shortfall of the same product, from four weeks before its start to two weeks after its end. Ordinary weeks lie outside these margins and more than four weeks away from any price increase.

For each increase we take the ten ordinary weeks of the same product with the closest average number of relevant threads in the preceding eight weeks, including ties. The change in discussion is computed for the matched weeks in the same way and averaged, and the ratio in Table~\ref{tab:increases} is the exponential of the average difference in log units. In the 10,000 resamples behind its confidence interval, increases of the same product that start within 13 weeks of each other are drawn together, and ordinary weeks are drawn in half-year blocks. Three of the 36 increases started in early 2019 and lack eight earlier weeks of data. The ratio lies between 0.96 and 1.09 when one product is left out or the number of matched weeks is changed. It is 1.15 with a threshold of 20\% for an increase (95\% CI 1.00 to 1.34) and 1.26 with a threshold of 30\% (0.96 to 1.56).

A week is flagged as a spike when the relevant threads about a product exceed the 95th percentile of its ordinary weeks over the whole study period. The threshold is four threads for avocados, two for lettuce and onions, and one for cucumbers. An event, a price increase or a five-week period that starts in an ordinary week is flagged when at least one of its first five weeks is flagged. With the 90th or 99th percentile, or with rules that compare a week with the average of the eight weeks before it, at least four of the seven food safety events and at most five of the twelve supply shortfalls are flagged. Counting the two weeks after each event, 29 of the 75 product-weeks flagged by the main rule fall in food safety events, 17 in the other documented disruptions and 29 in neither.

\section{Appendix D: Weekly Models}

\subsection{Topic Shares}

Table~\ref{tab:topicshares} gives the size of the two samples and the estimates in Figure~\ref{fig:topics}. The number of threads that mention the product, $N_{pt}$, is at least three in every product-week. Over all weeks, the 279 thread-weeks about rising prices consist of 163 for avocados, 64 for lettuce, 41 for onions and 11 for cucumbers. Confidence intervals come from 1,000 draws over blocks of eight weeks. Over the 1,144 product-weeks outside the margins around documented disruptions, the ratio is 1.30 for threads about rising prices (95\% CI 1.10 to 1.51) and 1.07 for relevant threads (0.97 to 1.19), and the first is 1.21 times the second (1.06 to 1.34).

Fitted to one product alone, the ratio for rising prices is 1.06 for onions (0.10 to 1.86) and 0.99 for cucumbers (0.03 to 6.75). With month and year effects for every product in the model for all products, the ratio is 1.27 for rising prices (1.12 to 1.49) and 1.04 for relevant threads (0.93 to 1.15). Without lettuce, the ratio for rising prices is 1.03 times that for relevant threads (0.90 to 1.35). When another product is left out, it is between 1.23 and 1.29 times as large.

\begin{table}[!t]
\centering
\footnotesize
\setlength{\tabcolsep}{4pt}
\begin{tabular}{@{}lrr@{}}
\toprule
 & & Weeks with \\
 & All weeks & comparison years \\
\midrule
\multicolumn{3}{@{}l}{\textit{All four products}} \\
Product-weeks & 1,580 & 1,150 \\
Thread-weeks & 98,564 & 75,820 \\
\quad Relevant & 1,259 & 992 \\
\quad About food safety & 458 & 351 \\
\quad About rising prices & 279 & 217 \\
\addlinespace
Overall activity & 0.98 [0.96, 1.01] & 1.00 [0.97, 1.03] \\
Share, relevant & 1.10 [0.99, 1.20] & 1.13 [1.01, 1.24] \\
Share, food safety & 1.09 [0.83, 1.33] & 1.05 [0.72, 1.50] \\
Share, rising prices & 1.36 [1.24, 1.48] & 1.29 [1.10, 1.48] \\
Rising prices over activity & 1.38 [1.26, 1.50] & 1.30 [1.10, 1.49] \\
Rising prices over relevant & 1.23 [1.12, 1.39] & 1.14 [1.01, 1.31] \\
\midrule
\multicolumn{3}{@{}l}{\textit{Without avocados}} \\
Product-weeks & 1,185 & 817 \\
Overall activity & 0.99 [0.97, 1.02] & 1.02 [0.99, 1.05] \\
Share, relevant & 1.03 [0.91, 1.16] & 1.07 [0.88, 1.23] \\
Share, food safety & 1.02 [0.83, 1.32] & 1.13 [0.76, 1.65] \\
Share, rising prices & 1.32 [1.15, 1.49] & 1.19 [0.78, 1.40] \\
Rising prices over activity & 1.33 [1.17, 1.49] & 1.17 [0.76, 1.39] \\
Rising prices over relevant & 1.29 [1.09, 1.51] & 1.12 [0.77, 1.31] \\
\bottomrule
\end{tabular}
\caption{Sample sizes, overall activity and topic shares. Thread-weeks cover all threads that mention the product. The other values are ratios for a 10\% increase in the wholesale price over four weeks, with 95\% confidence intervals. The last two rows of each part divide the ratio for rising prices by those for overall activity and for relevant threads.}
\label{tab:topicshares}
\end{table}

\subsection{Price Level and Price Change}

The second model in Table~\ref{tab:pricelevel} adds the wholesale price four weeks earlier, which is the log price index relative to the average for the product. With this starting price in the model, the ratios for the four-week change compare weeks that started from the same price. A model with the current price in its place has the same fit, as
\[
b\log P_t + c\,\Delta_4\log P_t = b\log P_{t-4} + (b+c)\,\Delta_4\log P_t .
\]
Its ratios for the four-week change compare weeks that ended at the same price (Table~\ref{tab:directions}).

\begin{table*}[!t]
\centering
\footnotesize
\setlength{\tabcolsep}{8pt}
\begin{tabular}{@{}lrrrrr@{}}
\toprule
 & \multicolumn{2}{c}{Change only} & \multicolumn{3}{c@{}}{Change and starting price} \\
\cmidrule(lr){2-3}\cmidrule(l){4-6}
 & 10\% increase & 10\% decrease & 10\% increase & 10\% decrease & Start 10\% higher \\
\midrule
All four products & 1.36 [1.24, 1.48] & 1.26 [1.04, 1.42] & 1.38 [1.23, 1.52] & 0.98 [0.79, 1.15] & 1.24 [1.15, 1.31] \\
Without avocados & 1.32 [1.15, 1.49] & 1.23 [0.94, 1.39] & 1.33 [1.15, 1.50] & 1.07 [0.80, 1.39] & 1.12 [0.94, 1.21] \\
Without cucumbers & 1.36 [1.25, 1.50] & 1.26 [1.04, 1.42] & 1.39 [1.26, 1.53] & 0.97 [0.80, 1.15] & 1.24 [1.15, 1.33] \\
Without lettuce & 1.25 [1.04, 1.57] & 0.91 [0.61, 1.33] & 1.40 [1.13, 1.67] & 0.74 [0.48, 1.07] & 1.31 [1.18, 1.47] \\
Without onions & 1.35 [1.23, 1.49] & 1.32 [1.06, 1.51] & 1.37 [1.20, 1.53] & 1.02 [0.81, 1.22] & 1.24 [1.15, 1.33] \\
\bottomrule
\end{tabular}
\caption{Ratios for the share of threads about rising prices over all weeks, with 95\% confidence intervals. The first model has the four-week change in the wholesale price, and the second adds the price four weeks earlier.}
\label{tab:pricelevel}
\end{table*}

\subsection{Retail Prices}

Advertised prices are the promotional prices in a weekly report on supermarket advertisements, which lists the average advertised price of each item~\citep{usda2026retail}. A price index is built from the national averages in the same way as for wholesale prices, with one item for each combination of variety, size and organic label. In food safety events, advertised prices fell by 2\% on average, and the difference between the two types of event is 2 percentage points (95\% CI $-4$ to 8). The consumer price index for lettuce covers prices in stores and is published monthly for the average U.S. city~\citep{bls2026lettuce}. Each day is assigned the value of its month, and the days are averaged by week.

Table~\ref{tab:retailmodel} relates the share of threads about rising prices to both prices. Within products, the correlation of the two is 0.11 for four-week changes and 0.50 for price levels.

\begin{table}[!t]
\centering
\footnotesize
\setlength{\tabcolsep}{4pt}
\begin{tabular}{@{}lrr@{}}
\toprule
 & All four & Without \\
 & products & avocados \\
\midrule
\multicolumn{3}{@{}l}{\textit{Four-week change}} \\
Wholesale price & 1.36 [1.24, 1.50] & 1.32 [1.14, 1.50] \\
Advertised price & 1.00 [0.78, 1.19] & 1.25 [0.78, 1.75] \\
Wholesale over advertised & 1.35 [1.12, 1.76] & 1.06 [0.69, 1.84] \\
\addlinespace
\multicolumn{3}{@{}l}{\textit{Price level}} \\
Wholesale price & 1.25 [1.18, 1.34] & 1.18 [1.05, 1.26] \\
Advertised price & 1.01 [0.88, 1.13] & 0.88 [0.66, 1.12] \\
\bottomrule
\end{tabular}
\caption{Ratios for the share of threads about rising prices when the wholesale or the advertised price was 10\% higher, from models that contain both, with 95\% confidence intervals. The models use 1,564 product-weeks, or 1,173 without avocados. Four-week changes are increases, and price levels are relative to the average of each product.}
\label{tab:retailmodel}
\end{table}

\subsection{Weekly Shipments}

In the second version of the weekly model, the price change is replaced by the shipment deficit and an indicator for the first five weeks of each food safety event. The deficit is the log of the usual level minus the log of the total over the last four weeks. Wholesale and advertised prices enter as the log difference from their usual level in a linear regression with product and year effects. News articles and Google searches enter in logs with product, month and year effects, and Google searches also have an effect for each product in each of the three periods in which they were downloaded. The 1,114 product-weeks run from January 2021 to September 2026 and leave out the weeks from four weeks before the start to two weeks after the end of each trade restriction or change in demand. Among them, 48 are in the first five weeks of a food safety event, and 111 have four-week shipments at least 10\% below their usual level.

With other terms in the model, other weeks or one product left out, the price ratio for shipments 10\% lower lies between 1.11 and 1.19. The ratio for relevant threads in the weeks of a food safety event is 3.34 with news coverage added (95\% CI 2.14 to 5.23) and lies between 3.87 and 6.90 otherwise. For threads about rising prices, the ratio for shipments 10\% lower is 1.34 for all products and 1.08 (0.80 to 1.34) without avocados.

\subsection{Seasonal and Abnormal Price Changes}

The seasonal part of a four-week price change is the average change over the same weeks in the comparison years, and the abnormal part is the remainder. A year is left out when any of these weeks lies between four weeks before the start and two weeks after the end of a documented disruption. When the two parts have coefficients of their own in the weekly model, the ratio for relevant threads is 1.14 for a 10\% abnormal increase (95\% CI 1.01 to 1.31) and 0.92 for a 10\% seasonal increase (0.75 to 1.19), and the first is 1.25 times the second (0.93 to 1.59). In four variants of the model, the ratio of the two lies between 1.10 and 1.53, and its interval lies above 1 when the seasonal part uses past years only or month effects are left out.

\subsection{Price Forecasts}

The forecasts start in January 2021 and move forward in blocks of four weeks, and the models are trained again before each block on all earlier weeks. The outcome is the change in the log price index over the next one or four weeks, or whether the four-week change is large. A change counts as large when it is at least the 85th percentile of absolute changes for the product in the training weeks. Past prices enter as recent weekly changes, the distance from averages of the last 8 to 52 weeks, the change over a year, the season and the product. The Reddit variables are the numbers of relevant texts in total and by topic and the share of each topic. The other online signals are Google searches~\citep{google2026trends}, the volume and tone of news in GDELT~\citep{gdelt2017doc}, food recalls listed by the FDA~\citep{fda2026enforcement}, and Wikipedia page views~\citep{wikimedia2026pageviews}.

Ridge regression, gradient boosting and random forests forecast the price change, and logistic regression and gradient boosting forecast large changes. Past prices alone score higher in 14 of the 16 comparisons with models that add Reddit data or all online signals. The largest gain in $R^2$ from Reddit is less than 0.01, with a one-sided $p$ of .28 from a block bootstrap. For large price changes, adding Reddit changes the area under the ROC curve by $-0.023$ with logistic regression and $-0.015$ with gradient boosting, and both confidence intervals include zero.
\clearpage


\section*{Supplementary material}

# Supplementary Tables

What Online Attention Measures and Misses: Evidence from Fresh Produce Markets

These tables give further results of the analyses described in the paper and its appendix. Terms and measures are those of the paper.

# Data and Events

| Disruption | Start | End |
| --- | ---: | ---: |
| *Food safety events* | | |
| Salinas romaine, *E. coli* | Nov 21, 2019 | Jan 15, 2020 |
| Bagged salads, *Cyclospora*† | Jun 19, 2020 | Aug 28, 2020 |
| Red onions, *Salmonella* | Jul 31, 2020 | Oct 8, 2020 |
| Recalled romaine, *E. coli*† | Nov 6, 2020 | Dec 18, 2020 |
| Greenhouse salads, *Salmonella* | Jul 14, 2021 | Sep 22, 2021 |
| Chihuahua onions, *Salmonella*† | Oct 20, 2021 | Dec 29, 2021 |
| Packaged salads, *Listeria*† | Dec 20, 2021 | Feb 28, 2022 |
| Restaurant romaine, *E. coli*† | Aug 19, 2022 | Oct 4, 2022 |
| Diced onions, *Salmonella* | Oct 23, 2023 | Dec 4, 2023 |
| Florida cucumbers, *Salmonella*† | May 31, 2024 | Aug 9, 2024 |
| Restaurant onions, *E. coli* | Oct 22, 2024 | Dec 3, 2024 |
| Sonora cucumbers, *Salmonella* | Nov 27, 2024 | Jan 8, 2025 |
| Florida cucumbers, *Salmonella* | May 19, 2025 | Jun 30, 2025 |
| Mexican iceberg, *Cyclospora*† | Jul 17, 2026 | Sep 11, 2026 |
| *Production losses* | | |
| Salinas lettuce, plant disease† | Sep 2020 | Nov 2020 |
| Northwest onions, heat† | Aug 2021 | Mar 2022 |
| Fall lettuce, cold and rain† | Oct 18, 2021 | Dec 2021 |
| California lettuce, virus and heat† | Sep 2022 | Dec 2022 |
| Cucumbers, hurricanes and cold | Dec 26, 2022 | Feb 2023 |
| Salinas lettuce, flooding | Apr 2023 | May 2023 |
| Fall lettuce, heat and cold | Nov 2024 | Dec 2024 |
| Salinas lettuce, heat and disease | Oct 2025 | Nov 2025 |
| Florida cucumbers, freezes | Feb 2026 | Apr 2026 |
| *Trade restrictions* | | |
| Avocados, threat to close the border | Mar 29, 2019 | Apr 4, 2019 |
| Avocados, halt of Mexican imports | Feb 11, 2022 | Feb 18, 2022 |
| Avocados, Texas truck inspections | Apr 8, 2022 | Apr 15, 2022 |
| Avocados, pause of inspections | Jun 14, 2024 | Jun 21, 2024 |
| All products, 25% tariff | Mar 4, 2025 | Mar 6, 2025 |
| Avocados, pause of inspections | Aug 5, 2026 | Aug 13, 2026 |
| *Changes in demand* | | |
| All products, COVID-19 closures | Mar 13, 2020 | Apr 2020 |
| Cucumbers, viral salad videos | Jul 2024 | Sep 2024 |

Table S1: The 37 documented disruptions. A row for all products counts as four. A dagger marks a food safety event or production loss that overlaps with a different type of event or disruption to the same product. Dates without a day are approximate.

| Group | Communities | Threads | Share |
|---|---|---:|---:|
| Cooking and shopping | Cooking, EatCheapAndHealthy, Frugal, budgetfood, MealPrepSunday, AskCulinary, HelloFresh, Salads, avocado, GroceryStores, inflation | 324 | 29% |
| Grocery stores | traderjoes, Costco, aldi, wholefoods, kroger, Wegmans, HEB, Publix | 267 | 24% |
| Restaurants | KitchenConfidential, fastfood, McDonalds, Chipotle | 266 | 24% |
| News | news, Economics | 135 | 12% |
| Farming | vegetablegardening, agriculture, farming, Homesteading, produce | 63 | 6% |
| Cities | LosAngeles, chicago, nyc, boston, Atlanta, philadelphia, Detroit, Miami, baltimore | 47 | 4% |

Table S2: Reddit communities in our data. Threads is the number of threads with at least one relevant text from January 2019 to September 2026, and share is their percentage of all 1,102 such threads.

| | All | Avoc. | Lett. | Onions | Cuc. |
|---|---:|---:|---:|---:|---:|
| Collected | 225,926 | 50,167 | 28,655 | 121,464 | 39,353 |
| After keyword rules | 83,203 | 18,646 | 11,286 | 46,719 | 12,274 |
| After classifier | 12,417 | 5,848 | 3,535 | 2,836 | 512 |
| Labeled relevant | 4,665 | 1,517 | 1,985 | 1,057 | 145 |

Table S3: Number of texts after each stage of selection. A text that names two products counts once in the total and once for each product.

| Topic | Definition | Example | Threads |
|---|---|---|---:|
| Food safety | An outbreak, contamination, illness or recall linked to the product as sold | A reader asks whether onions bought before a recall are safe to eat | 379 |
| Price | A price that rose, fell, or is unusually high or low | A poster says that avocados have doubled in price | 352 |
| Supply | A shortage or recovery across stores or an area, a poor harvest, or imports halted or resumed | A cook hears from the distributor that romaine has run out | 306 |
| Quality | Produce on sale that is worse than usual across stores or weeks | A shopper finds brown avocados in every store | 260 |
| Demand | People buying or eating more or less of the product | A family stops buying lettuce after a recall | 237 |

Table S4: Topics in the codebook and the number of relevant threads that raise each topic by the labels of the model. A thread can raise several topics. The examples are in our own words.

# Event Comparisons

| | | Discussion | | Price change | | Price against other years | |
|---|---|---|---|---|---|---|---|
| Setting | Events | Difference | $p$ | Difference | $p$ | Difference | $p$ |
| Main comparison | 12/7 | −0.89 [−1.61, −0.29] | .002 | 21 [9, 35] | .031 | 21 [6, 35] | .044 |
| *Event window* | | | | | | | |
| Three weeks | 12/7 | −1.35 [−2.22, −0.62] | <.001 | 21 [10, 33] | .018 | 22 [4, 38] | .068 |
| Nine weeks | 12/7 | −0.69 [−1.31, −0.19] | .005 | 18 [4, 35] | .074 | 18 [7, 28] | .021 |
| Weeks 1 to 4 | 12/7 | −0.66 [−1.41, −0.07] | .012 | 21 [8, 36] | .034 | 22 [7, 35] | .038 |
| *Start of the event* | | | | | | | |
| One week earlier | 12/7 | −0.87 [−1.54, −0.30] | .002 | 19 [8, 32] | .022 | 19 [4, 34] | .072 |
| One week later | 12/7 | −0.01 [−0.51, 0.35] | .96 | 18 [6, 32] | .039 | 21 [7, 33] | .027 |
| *Counts of threads* | | | | | | | |
| Constant of 0.1 | 12/7 | −1.21 [−2.47, −0.23] | .010 | | | | |
| Constant of 0.25 | 12/7 | −1.05 [−1.98, −0.30] | .003 | | | | |
| Constant of 1 | 12/7 | −0.71 [−1.27, −0.25] | .001 | | | | |
| Posts only | 12/7 | −0.93 [−1.61, −0.34] | .002 | | | | |
| Threads with a food safety term | 12/7 | −1.00 [−1.54, −0.47] | <.001 | | | | |
| Threads with a price term | 12/7 | 0.11 [−0.16, 0.36] | .40 | | | | |
| Threads with a supply term | 12/7 | 0.03 [−0.47, 0.52] | .91 | | | | |
| *Seasonal adjustment* | | | | | | | |
| Discussion adjusted like prices | 12/7 | −0.71 [−1.55, 0.03] | .035 | | | | |
| Prices not adjusted | 12/7 | | | 14 [3, 27] | .076 | | |
| Other years without disruptions | 8/5 | | | 19 [5, 35] | .089 | 20 [6, 33] | .038 |
| All other years | 12/7 | | | 20 [8, 34] | .018 | 23 [6, 40] | .041 |
| All other years, yearly growth taken out | 12/7 | | | 20 [8, 34] | .018 | 13 [0, 26] | .12 |
| *Definition of a shortfall* | | | | | | | |
| At least 15% below usual | 4/7 | −1.06 [−1.80, −0.48] | .083 | 4 [−16, 17] | .63 | 28 [12, 39] | .008 |
| At least 20% below usual | 4/7 | −1.27 [−2.08, −0.65] | .067 | 4 [−16, 17] | .64 | 29 [12, 40] | .008 |
| Yearly growth taken out | 8/7 | −0.95 [−1.70, −0.36] | .002 | 17 [1, 36] | .15 | 18 [2, 33] | .067 |
| *Set of events* | | | | | | | |
| All food safety events | 12/14 | −0.82 [−1.35, −0.38] | .001 | 23 [9, 39] | .008 | 16 [1, 29] | .060 |
| All supply shortfalls | 18/7 | −1.00 [−1.75, −0.37] | .002 | 18 [8, 34] | .040 | 29 [17, 45] | .002 |
| Iceberg outbreak of 2026 added | 12/8 | −1.12 [−1.87, −0.44] | .001 | 26 [11, 44] | .005 | 21 [6, 34] | .037 |
| Red onion outbreak of 2020 left out | 12/6 | −0.57 [−0.97, −0.18] | .005 | 21 [9, 35] | .031 | 19 [4, 33] | .081 |
| Reported production losses | 5/7 | −0.94 [−1.75, −0.21] | .058 | 10 [2, 17] | .050 | 19 [−3, 38] | .10 |
| From 2021 on, products with both types | 10/5 | −0.44 [−0.86, −0.09] | .017 | 21 [9, 36] | .058 | 13 [−3, 26] | .33 |
| *Product left out* | | | | | | | |
| Avocados | 10/7 | −0.88 [−1.61, −0.29] | .003 | 19 [7, 34] | .019 | 17 [1, 33] | .12 |
| Cucumbers | 8/5 | −1.21 [−2.11, −0.46] | .003 | 25 [9, 45] | .064 | 30 [9, 46] | .047 |
| Lettuce | 7/5 | −0.89 [−1.86, −0.14] | .021 | 15 [4, 30] | .057 | 18 [4, 32] | .071 |
| Onions | 11/4 | −0.49 [−0.96, −0.05] | .025 | 22 [9, 38] | .044 | 21 [5, 37] | .12 |

Table S5: Differences under other settings, supply shortfalls minus food safety events, with 95% confidence intervals and $p$-values. Events gives the number of supply shortfalls and of food safety events. Discussion is in log units and prices are in percentage points. Price change is measured from the eight weeks before the event, and the last two columns compare the price with the same weeks in the other years. Moving the start one week later places week 0 in the pre-event period. Among the rows on seasonal adjustment, the third leaves out the years with a documented disruption in the weeks compared, and its last two columns cover ten supply shortfalls and six food safety events. The next two use all study years, and yearly growth is the average change from one year to the next. The rows on all events add those that overlap with a different type of event or disruption, among them the iceberg outbreak of 2026. The row from 2021 on covers cucumbers, lettuce and onions. The other definitions of a shortfall are compared with the seven food safety events of the main comparison.

| Week | Discussion | | Price | | Shipments | |
| --- | --- | --- | --- | --- | --- | --- |
| | Short. | Safety | Short. | Safety | Short. | Safety |
| Before | 1 | 1 | 0 | 0 | +3 | +3 |
| 0 | 0.95 | 5.89 | +17 | −1 | −15 | +3 |
| 1 | 0.70 | 5.73 | +23 | +1 | −15 | +7 |
| 2 | 1.04 | 1.19 | +24 | +3 | −7 | +5 |
| 3 | 0.97 | 1.30 | +26 | +5 | −12 | +11 |
| 4 | 0.90 | 1.00 | +23 | +2 | −1 | +14 |
| 5 | 0.83 | 1.00 | +18 | −1 | +2 | −10 |
| 6 | 0.63 | 1.41 | +15 | 0 | −5 | +12 |
| 7 | 1.07 | 1.00 | +18 | +4 | +2 | +5 |
| 8 | 0.79 | 1.78 | +20 | +8 | −2 | +11 |

Table S6: Averages by week from the start of an event. Short. stands for supply shortfalls and Safety for food safety events. Discussion is the ratio of relevant threads to their pre-event level, and prices are the seasonally adjusted change from that level in percent. Shipments are the percentage difference from the same weeks in the other years, and the first row gives their average over the eight weeks before the start.

| | | Discussion | | Price | |
| --- | --- | --- | --- | --- | --- |
| Product | Events | Short. | Safety | Short. | Safety |
| Avocados | 2/0 | 0.85 | | +32% | |
| Cucumbers | 4/2 | 1.08 | 1.24 | +11% | −1% |
| Lettuce | 5/2 | 0.79 | 1.72 | +33% | +6% |
| Onions | 1/3 | 0.96 | 3.81 | −2% | +1% |

Table S7: Averages by product in the five weeks from the start of an event. Events gives the number of supply shortfalls and of food safety events. Discussion is the ratio to the pre-event level, and prices are the seasonally adjusted change from that level.

| Food safety event | Year | Illnesses | Discussion |
| --- | --- | --- | --- |
| Mexican iceberg, *Cyclospora*[†] | 2026 | 12,883 | 13.46 |
| Red onions, *Salmonella* | 2020 | 1,127 | 15.02 |
| Chihuahua onions, *Salmonella*[†] | 2021 | 1,040 | 1.97 |
| Bagged salads, *Cyclospora*[†] | 2020 | 701 | 0.83 |
| Florida cucumbers, *Salmonella*[†] | 2024 | 551 | 1.78 |
| Salinas romaine, *E. coli* | 2019 | 177 | 2.87 |
| Sonora cucumbers, *Salmonella* | 2024 | 113 | 1.67 |
| Restaurant romaine, *E. coli*[†] | 2022 | 109 | 1.31 |
| Restaurant onions, *E. coli* | 2024 | 104 | 3.01 |
| Diced onions, *Salmonella* | 2023 | 80 | 1.23 |
| Florida cucumbers, *Salmonella* | 2025 | 69 | 0.92 |
| Greenhouse salads, *Salmonella* | 2021 | 31 | 1.03 |
| Packaged salads, *Listeria*[†] | 2021 | 28 | 1.15 |
| Recalled romaine, *E. coli*[†] | 2020 | 18 | 1.63 |

Table S8: Illnesses and change in discussion in the 14 food safety events. Illnesses are the final counts published by the CDC and the FDA, added up where an event has two notices. Discussion is the change from the eight weeks before the event as in Table 3 of the paper. A dagger marks an event outside the main comparison.

| | Before | After | News | Discussion | Price |
|---|---:|---:|---:|---:|---:|
| Border threat, 2019 | 5 | 16 | 1.23 | 1.34 | +41% |
| Import halt, 2022 | 4 | 32 | 1.48 | 2.28 | +6% |
| Truck inspections, 2022[†] | 34 | 4 | 0.82 | 0.23 | +6% |
| Inspection pause, 2024 | 10 | 22 | 1.01 | 1.98 | +13% |
| Avocado tariff, 2025[†] | 24 | 20 | 1.07 | 1.01 | −8% |
| Cucumber tariff, 2025[†] | 1 | 2 | 1.17 | 1.10 | +14% |
| Lettuce tariff, 2025[†] | 3 | 0 | 1.55 | 0.57 | −4% |
| Onion tariff, 2025 | 3 | 3 | 1.21 | 0.98 | −10% |
| Inspection pause, 2026 | 19 | 16 | 1.06 | 1.16 | −8% |
| *Averages* | | | | | |
| Supply shortfalls | | | 0.96 | 0.90 | +22% |
| Trade restrictions | | | 1.19 | 1.47 | +8% |
| Food safety events | | | 1.37 | 2.20 | +2% |

Table S9: News coverage, discussion and prices after the nine trade restrictions, with the averages of the three types. Before and After are thread-weeks as in Table 1 of the paper. News coverage, discussion and prices are changes as in Table 3 of the paper. A dagger marks a restriction that is not part of the average. The 95% confidence intervals of the averages for trade restrictions are 1.07 to 1.33 for news coverage, 1.12 to 1.94 for discussion and −6% to 26% for prices. The threat, the halt, the inspections and the pauses concern avocados.

| Setting | $n$ | After | Matched | Ratio |
|---|---:|---:|---:|---:|
| Main comparison | 33 | 0.49 | 0.43 | 1.05 [0.91, 1.22] |
| *Threshold for an increase* | | | | |
| At least 10% | 37 | 0.58 | 0.43 | 1.09 [0.96, 1.25] |
| At least 20% | 22 | 0.61 | 0.43 | 1.15 [1.00, 1.34] |
| At least 30% | 10 | 0.98 | 0.55 | 1.26 [0.96, 1.56] |
| *Type of increase* | | | | |
| Abnormal | 12 | 0.65 | 0.50 | 1.12 [0.92, 1.42] |
| Seasonal | 14 | 0.33 | 0.35 | 0.98 [0.84, 1.17] |
| *Product left out* | | | | |
| Avocados | 24 | 0.33 | 0.22 | 1.09 [0.96, 1.25] |
| Cucumbers | 20 | 0.77 | 0.66 | 1.09 [0.87, 1.38] |
| Lettuce | 26 | 0.39 | 0.44 | 0.96 [0.84, 1.12] |
| Onions | 29 | 0.52 | 0.42 | 1.08 [0.93, 1.27] |
| *Number of matched weeks* | | | | |
| 5 | 33 | 0.49 | 0.43 | 1.06 [0.91, 1.22] |
| 20 | 33 | 0.49 | 0.44 | 1.06 [0.92, 1.22] |
| 40 | 33 | 0.49 | 0.42 | 1.07 [0.93, 1.24] |
| *Constant added to counts* | | | | |
| 0.1 | 33 | 0.49 | 0.43 | 1.11 [0.84, 1.48] |
| 1 | 33 | 0.49 | 0.43 | 1.04 [0.94, 1.14] |
| *First week counted* | | | | |
| Two weeks earlier | 33 | 0.36 | 0.40 | 0.98 [0.88, 1.09] |
| Four weeks earlier | 32 | 0.34 | 0.44 | 0.95 [0.85, 1.04] |

Table S10: Discussion after price increases under other settings. Columns are as in Table 6 of the paper. An increase is abnormal when the abnormal part of the price change (Appendix D of the paper) reached at least 15% in one of its weeks and seasonal otherwise. The other seven increases have too few comparison years to be classified.

| Rule | Food safety | Supply shortfalls | Price increases | Ordinary periods |
|---|---:|---:|---:|---:|
| *Above a percentile of ordinary weeks* | | | | |
| 90th | 6 | 5 | 9 of 36 | 26% |
| 95th (main rule) | 6 | 3 | 4 of 36 | 7% |
| 99th | 5 | 2 | 2 of 36 | 2% |
| *Above the previous eight weeks* | | | | |
| 2 threads, 2× average | 6 | 5 | 10 of 33 | 31% |
| 3 threads, 3× average | 6 | 3 | 6 of 33 | 9% |
| 5 threads, 3× average | 4 | 0 | 1 of 33 | 2% |

Table S11: Food safety events (of seven), supply shortfalls (of twelve), price increases and ordinary five-week periods flagged by each rule. The lower rules compare a week with the previous eight weeks, which three price increases lack.

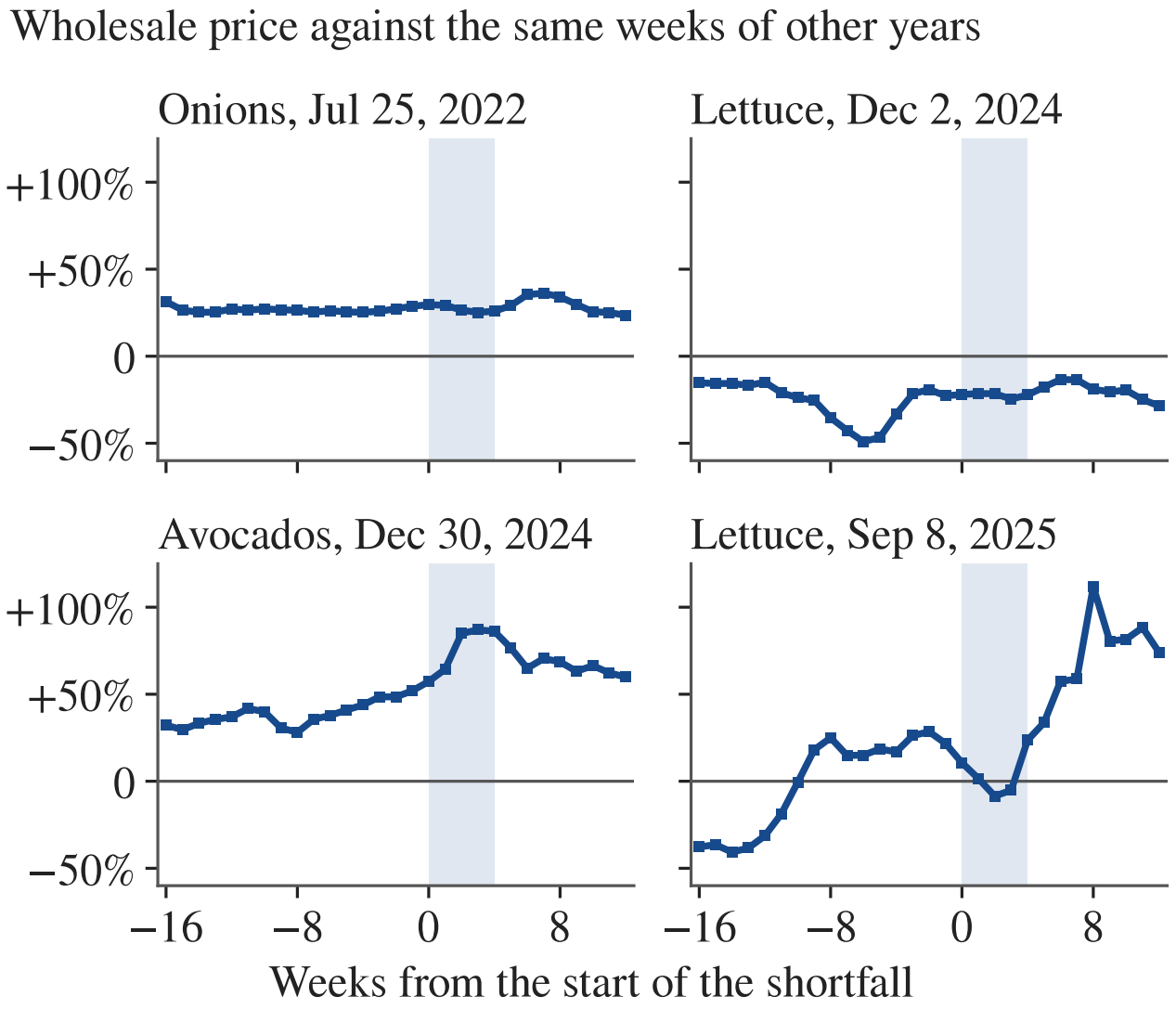


Figure S1: Wholesale prices around the start of the four supply shortfalls at the threshold of 15%. Each line is the difference from the same weeks of the two years before and the two years after, and 0 marks no difference. The shaded weeks are the first five weeks of the shortfall.

# Weekly Models

| | Product-weeks | Mention product | Relevant | Food safety | Rising prices |
|---|---:|---:|---:|---:|---:|
| *All weeks* | | | | | |
| Avocados | 395 | 20,186 | 530 | 29 | 163 |
| Lettuce | 395 | 12,921 | 397 | 269 | 64 |
| Onions | 395 | 46,257 | 267 | 135 | 41 |
| Cucumbers | 395 | 19,200 | 65 | 25 | 11 |
| All | 1,580 | 98,564 | 1,259 | 458 | 279 |
| *Weeks with comparison years* | | | | | |
| Avocados | 333 | 17,115 | 468 | 15 | 151 |
| Lettuce | 210 | 8,190 | 241 | 185 | 28 |
| Onions | 308 | 37,383 | 236 | 131 | 30 |
| Cucumbers | 299 | 13,132 | 47 | 20 | 8 |
| All | 1,150 | 75,820 | 992 | 351 | 217 |

Table S12: Thread-weeks in the two samples of the weekly model.

| Setting | Price, shipments 10% lower | Relevant threads, weeks of a food safety event |
| --- | --- | --- |
| Main model | 1.15 [1.11, 1.19] | 5.85 [2.85, 8.55] |
| *Terms of the model* | | |
| Product-by-year effects | 1.15 [1.10, 1.19] | 4.51 [1.87, 6.89] |
| News coverage added | | 3.34 [2.14, 5.23] |
| *Weeks in the model* | | |
| Shipments, eight weeks | 1.19 [1.14, 1.24] | 5.82 [2.82, 8.32] |
| Event weeks 0 to 9 | 1.15 [1.11, 1.18] | 3.87 [1.97, 5.52] |
| Other disruptions kept | 1.15 [1.12, 1.19] | 5.78 [2.88, 8.61] |
| *Left out* | | |
| Two most discussed | 1.15 [1.11, 1.19] | 4.11 [1.66, 7.64] |
| Avocados | 1.11 [1.06, 1.15] | 5.22 [2.66, 7.36] |
| Cucumbers | 1.16 [1.12, 1.20] | 5.12 [1.98, 7.82] |
| Lettuce | 1.14 [1.10, 1.19] | 6.90 [2.38, 12.31] |
| Onions | 1.18 [1.14, 1.23] | 6.79 [1.87, 11.90] |

Table S13: Weekly model under other settings. Values are ratios with 95% confidence intervals, as in Table 5 of the paper. News coverage enters in logs. Other disruptions are the weeks near trade restrictions and changes in demand.

| | Abnormal | Seasonal | Abn./seas. |
| --- | --- | --- | --- |
| Main model | 1.14 [1.01, 1.31] | 0.92 [0.75, 1.19] | 1.25 [0.93, 1.59] |
| Weeks near disruptions left out | 1.15 [1.01, 1.43] | 1.04 [0.82, 1.32] | 1.10 [0.81, 1.55] |
| Seasonal part from past years only | 1.13 [1.02, 1.29] | 0.74 [0.55, 1.09] | 1.53 [1.02, 2.19] |
| Without month effects | 1.13 [0.99, 1.33] | 0.84 [0.70, 1.08] | 1.35 [1.06, 1.67] |
| Counts, product-by-year effects | 1.14 [0.99, 1.36] | 0.91 [0.74, 1.15] | 1.25 [0.94, 1.63] |

Table S14: Rate ratios for relevant threads per 10% increase in the abnormal and seasonal parts of the four-week price change, with 95% confidence intervals. Abn./seas. is the ratio of the two.

| | Past prices | Adding Reddit | Adding all online |
| --- | --- | --- | --- |
| *One week ahead,* $R^2$ | | | |
| Ridge regression | 0.333 | 0.304 | 0.290 |
| Gradient boosting | 0.283 | 0.291 | 0.268 |
| Random forest | 0.320 | 0.323 | 0.316 |
| *Four weeks ahead,* $R^2$ | | | |
| Ridge regression | 0.102 | 0.099 | 0.089 |
| Gradient boosting | 0.220 | 0.174 | 0.163 |
| Random forest | 0.200 | 0.190 | 0.170 |
| *Large price change, area under the ROC curve* | | | |
| Logistic regression | 0.617 | 0.594 | 0.569 |
| Gradient boosting | 0.590 | 0.575 | 0.583 |

Table S15: Forecasts of wholesale prices with and without online signals, January 2021 to September 2026. $R^2$ compares the squared error with a forecast of no change, over 1,196 product-weeks for one week ahead and 1,184 for four.


\end{document}